\documentclass[aps,prl,reprint,superscriptaddress,amsmath,amssymb,longbibliography]{revtex4-2}
\usepackage{graphicx}
\usepackage{booktabs}
\ifdefined\XeTeXversion\DeclareFontShape{TU}{lmr}{bx}{it}{<->ssub*lmr/m/it}{}\fi
\usepackage[hidelinks,breaklinks]{hyperref}
\makeatletter
\let\auto@bib@innerbib\@empty
\let\write@bibliographystyle\relax
\makeatother
\hypersetup{
  pdftitle={Agentic Probe of Hyperbolic Cavities: From Theory to Experiment},
  pdfauthor={Suheng Xu et al.}
}
\begin{document}
\title{Agentic Probe of Hyperbolic Cavities: From Theory to Experiment}

\author{Suheng Xu}
\email{sx2277@columbia.edu}
\affiliation{Department of Physics, Columbia University, New York, New York 10027, USA}
\author{Konstantin B. Pejakovic}
\affiliation{Department of Physics, Columbia University, New York, New York 10027, USA}
\affiliation{Department of Physics and Astronomy, University of California, Los Angeles, CA 90095, USA}
\author{Rocco Vitalone}
\affiliation{Department of Physics, Columbia University, New York, New York 10027, USA}
\author{Michael Dapolito}
\affiliation{Department of Physics, Columbia University, New York, New York 10027, USA}
\author{Yikai Huo}
\affiliation{Department of Physics, Columbia University, New York, New York 10027, USA}
\author{Samuel Moore}
\affiliation{Department of Physics, Columbia University, New York, New York 10027, USA}
\author{Neil Hazra}
\affiliation{Department of Physics, Columbia University, New York, New York 10027, USA}
\author{Matthew Fu}
\affiliation{Department of Physics, Columbia University, New York, New York 10027, USA}
\author{Yifan Su}
\affiliation{Department of Physics, Columbia University, New York, New York 10027, USA}
\author{Fuyang Tay}
\affiliation{Department of Physics, Columbia University, New York, New York 10027, USA}
\affiliation{Department of Chemistry, Columbia University, New York, New York 10027, USA}
\author{Francesco L. Ruta}
\affiliation{Department of Physics, Columbia University, New York, New York 10027, USA}
\author{Zhuquan Zhang}
\affiliation{Department of Physics, Columbia University, New York, New York 10027, USA}
\affiliation{Department of Chemistry, Columbia University, New York, New York 10027, USA}
\author{Yuchen Lin}
\affiliation{Department of Physics, Columbia University, New York, New York 10027, USA}
\author{Birui Yang}
\affiliation{Department of Physics, Columbia University, New York, New York 10027, USA}
\author{James H. Edgar}
\affiliation{Tim Taylor Department of Chemical Engineering, Kansas State University, Manhattan, KS 66506, USA}
\author{\'{A}ngel Rubio}
\affiliation{Theory Department, Max Planck Institute for the Structure and Dynamics of Matter and Center for Free-Electron Laser Science, 22761 Hamburg, Germany}
\affiliation{Center for Computational Quantum Physics, The Flatiron Institute, 162 5th Avenue, New York, New York 10010, USA}
\affiliation{Nano-Bio Spectroscopy Group, Universidad del Pa\'{i}s Vasco UPV/EHU, San Sebasti\'{a}n 20018, Spain}
\author{Andrew J. Millis}
\affiliation{Department of Physics, Columbia University, New York, New York 10027, USA}
\author{Milan Delor}
\affiliation{Department of Chemistry, Columbia University, New York, New York 10027, USA}
\author{Xiaoyang Zhu}
\affiliation{Department of Chemistry, Columbia University, New York, New York 10027, USA}
\author{Cory Dean}
\affiliation{Department of Physics, Columbia University, New York, New York 10027, USA}
\author{Abhay Pasupathy}
\affiliation{Department of Physics, Columbia University, New York, New York 10027, USA}
\author{Mengkun Liu}
\affiliation{Department of Physics and Astronomy, Stony Brook University, Stony Brook, New York 11794, USA}
\author{D. N. Basov}
\email{db3056@columbia.edu}
\affiliation{Department of Physics, Columbia University, New York, New York 10027, USA}

\begin{abstract}

\textbf{Connecting physical reasoning to instrument control is essential for agent-enabled experimental physics. Here we introduce AIDAA (AI-driven Data Acquisition and Analysis), a collaborative multi-agent platform that formulated a falsifiable hypothesis and then planned and executed nano-optical experiments under researcher supervision. Tasked with probing the photonic local density of states in proximity to a hexagonal boron nitride hyperbolic planar cavity, AIDAA designed an experiment based on scattering-type scanning near-field optical microscopy (s-SNOM). Measurements at multiple frequencies showed that the tip-scattered signal decayed as the tip was retracted, with a decay profile that varied with frequency. An electrodynamic model attributes this frequency dependence to the diminishing contribution of high-momentum modes with height and predicts enhanced photonic local density of states and vacuum electric-field fluctuations at heights beyond 150 nm above the surface. These results establish frequency-resolved near-field decay as a scattering-based probe of optical mode confinement in hyperbolic cavities.}

\end{abstract}

\maketitle

Nano-optical experiments using scattering-type scanning near-field optical microscopy (s-SNOM) present a demanding case study for agent-enabled experimental physics. The technique records spatially resolved maps of scattered optical amplitude and phase at the nanoscale across experimental conditions including illumination frequency, temperature, gate voltage, applied magnetic field and probe geometry \cite{ref1,ref2}. This abundance of observables comes with a complication: the measured signal depends on how the probe couples to the sample, so a quantitative account of that interaction is needed to infer material properties. Scientific agents have already assisted microscopy workflows \cite{ref3,ref4,ref5} by optimizing data acquisition and modeling \cite{ref6,ref7,ref8,ref9,ref10}. Here we ask whether agents can also use a physical model to identify an observable, design a corresponding measurement, operate instruments to acquire the data, and analyze the results with quantitative modeling. To bridge modeling and experiment, we developed AIDAA (AI-driven Data Acquisition and Analysis), a collaborative multi-agent platform that connects these steps within objectives and safeguards set by the researchers.

Our line of inquiry concerns the spatial reach of the photonic local density of states (PLDOS) above hexagonal boron nitride (hBN), a prototypical hyperbolic planar cavity. A common approach to probing the PLDOS is to measure the spontaneous emission rate of a nearby emitter (the Purcell effect). However, emitters matching the hyperbolic spectral bands of hBN are not readily available. To sidestep this limitation, AIDAA took up a hypothesis to probe the PLDOS through scattering \cite{ref11} and asked whether a practical measurement was possible with s-SNOM. Electrodynamic modeling identified how the hyperbolic response should change the shape of the near-field signal as the tip retracts. The modeling gave the researchers and AIDAA a specific prediction to test: the dependence of the scattering signal on both frequency and height above the hBN surface. The measurements executed by AIDAA bear out this frequency dependence and, together with the electrodynamic model, indicate that an order-of-magnitude PLDOS enhancement extends more than 150 nm above the crystal.

\begin{figure*}[tbp]
\centering
\includegraphics[width=0.96\textwidth,height=0.47\textheight,keepaspectratio]{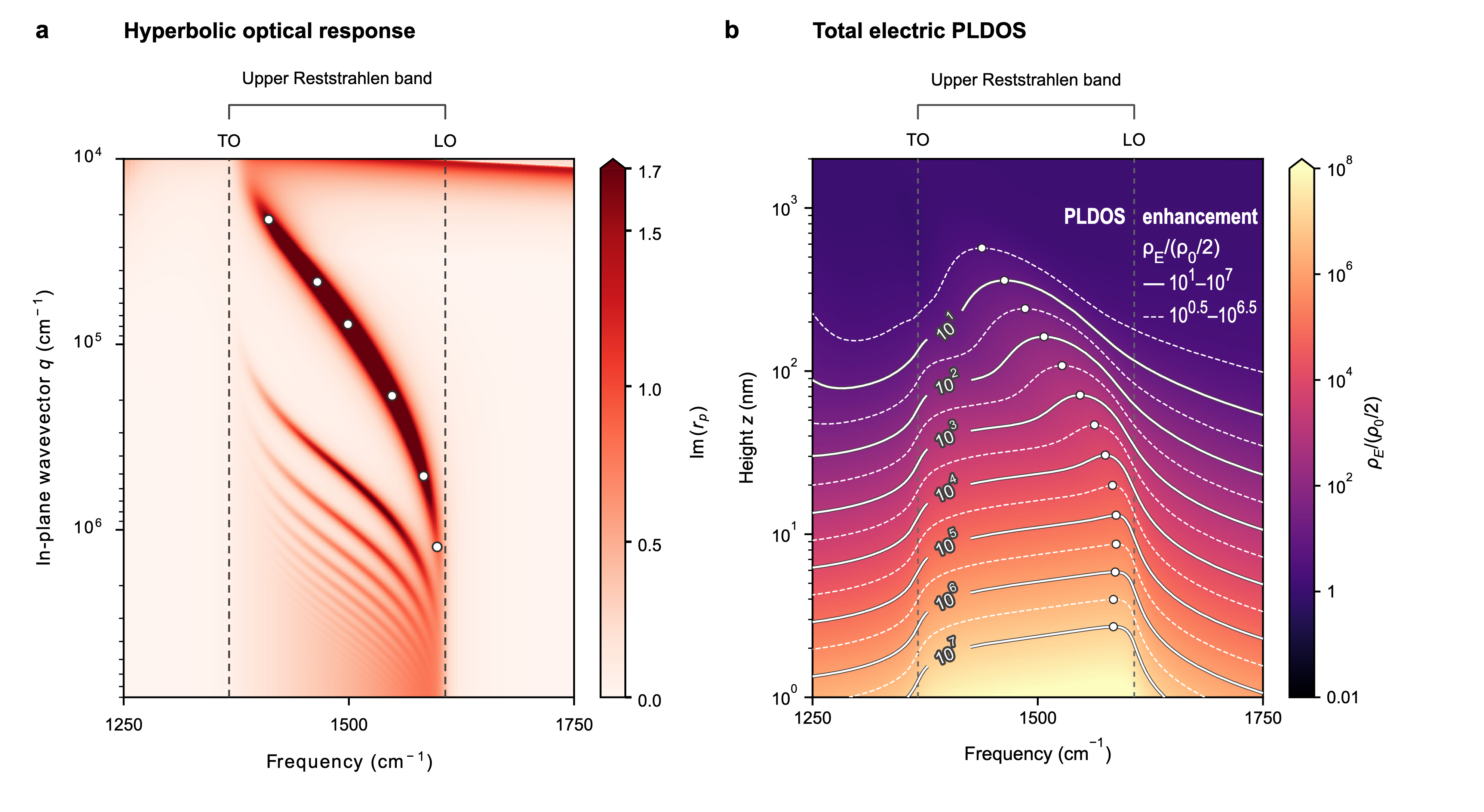}
\caption{Hyperbolic modes and height-dependent photonic local density of states above hBN. a, The imaginary part of the p-polarized reflection coefficient, \(\pmb{\mathrm{Im(}}{r}_{p}\pmb{\mathrm{)}}\), showing the momentum-frequency dispersion of guided hyperbolic modes calculated for a 68-nm hBN film on a 285-nm SiO\textsubscript{2}/Si substrate (Supplementary Note 1 \cite{ref36}). The in-plane wavevector axis \(q\) increases downward. White circles mark local spectral maxima along the first hyperbolic branch at selected wavevectors. b, Calculated total electric PLDOS versus frequency and observation height \(z\) above a 68-nm hBN film on 285-nm SiO\textsubscript{2}/Si. The color scale shows the PLDOS normalized to its electric vacuum PLDOS, \({\rho }_{E}\pmb{\mathrm{/(}}{\rho }_{\pmb{\mathrm{0}}}\pmb{\mathrm{/2)}}\). Solid contours mark decade levels and dashed contours mark half-decades. White circles identify the greatest height of each constant-PLDOS contour. Vertical dashed lines in both panels mark the TO and LO phonon frequencies that bound the upper Reststrahlen band. The Theory and Visualization subagents generated the calculations and plots following input from the researchers.}\label{fig:1}
\end{figure*}

\section*{\NoCaseChange{Hyperbolicity and the photonic density of states}}

Hexagonal boron nitride (hBN) is a layered polar crystal whose infrared-active lattice vibrations produce a strongly anisotropic dielectric response \cite{ref12,ref13,ref14}. Within its two Reststrahlen bands, the real parts of the in-plane and out-of-plane permittivities have opposite signs, supporting hyperbolic modes with in-plane momenta far exceeding those of free-space light \cite{ref15,ref16,ref17,ref18}. Recent evidence that electromagnetic fluctuations near hBN can alter the ground-state properties of a proximal superconductor \cite{ref19}, together with related predictions for hyperbolic heterostructures \cite{ref20}, motivates the question of how far these fluctuations extend into vacuum. We focus on the upper Reststrahlen band between the transverse-optical (TO) and longitudinal-optical (LO) phonon frequencies at 1,367 and 1,607 cm\textsuperscript{-1}, respectively. In this band, the in-plane permittivity is negative and the out-of-plane permittivity is positive. In a slab of finite thickness, reflections at the interfaces produce a ladder of dispersive modes \((\omega ,{q}_{i})\), where \(i\) is the mode index. The dispersive branches appear as maxima in the imaginary part of the calculated p-polarized reflection coefficient, \(Im({r}_{p})\) (Fig. 1a).

We posed two questions to AIDAA: How far above a finite hBN crystal do hyperbolic modes enhance the PLDOS? Can near-field scattering resolve the spatial profile of the PLDOS enhancement? The PLDOS quantifies the local spectral density of electromagnetic states that contribute to thermal and quantum electric-field fluctuations. Drawing principally on clues in Ref. \cite{ref11}, AIDAA used the reflection coefficient \({r}_{p}(q,\omega )\) to calculate the p-polarized contribution to the electric PLDOS (Supplementary Notes 1 and 2). The total electric PLDOS calculated for the 68-nm crystal shows enhancement by orders of magnitude over the electric vacuum reference within the upper Reststrahlen band (Fig. 1b) \cite{ref16,ref17,ref21,ref22}. A more than tenfold enhancement persists beyond 200 nm into vacuum. The predicted enhancement guided the choice of a height-resolved scattering measurement.

\begin{figure*}[tbp]
\centering
\includegraphics[width=\textwidth,height=0.54\textheight,keepaspectratio]{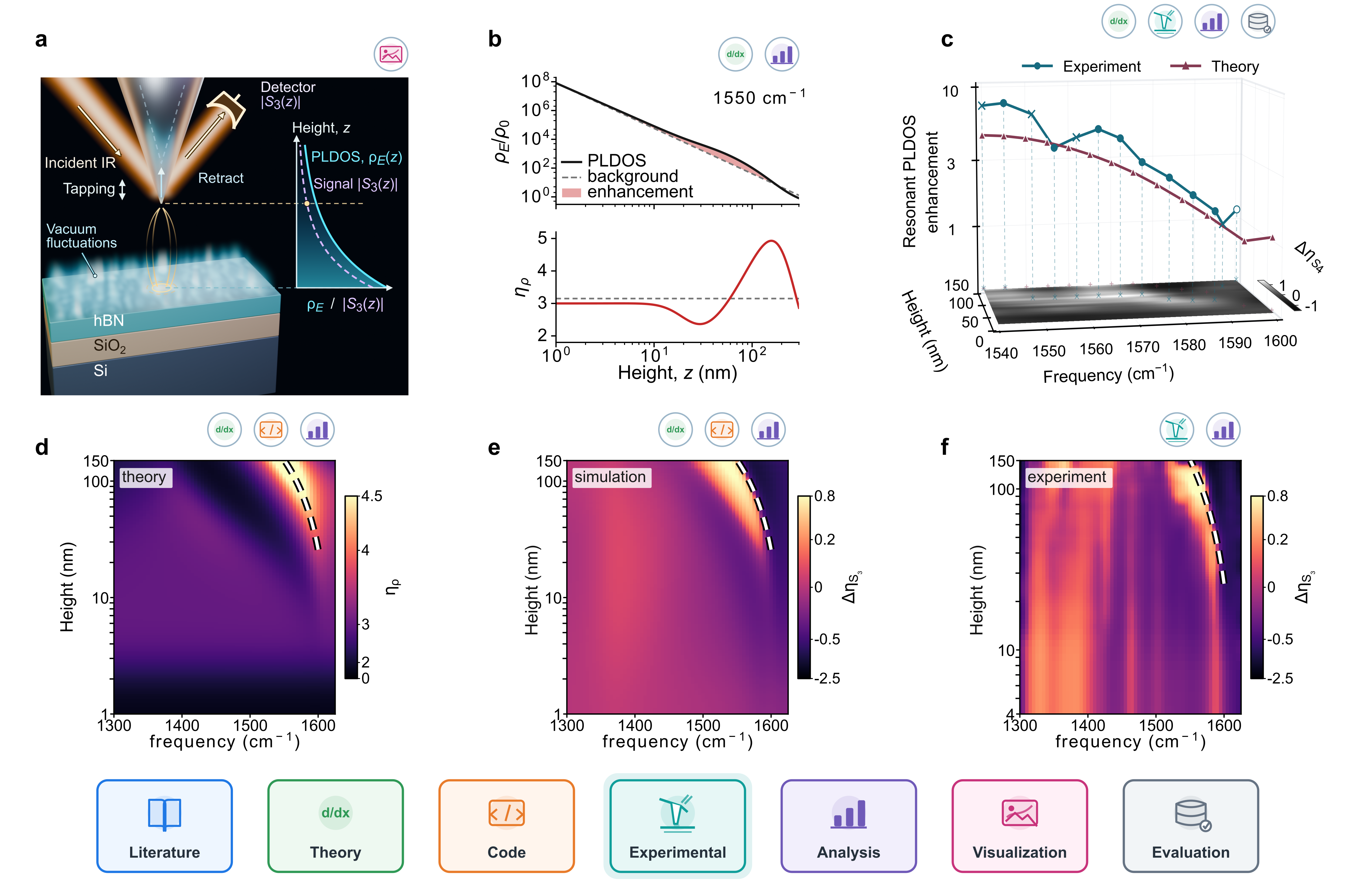}
\caption{Local photonic density of states above a hyperbolic hBN film. a, Schematic of the illuminated tapping s-SNOM tip retracting over height \(z\) above the hBN/SiO\textsubscript{2}/Si stack, with illustrative height-decay curves for the electric PLDOS \({\rho }_{E}\pmb{\mathrm{(}}z\pmb{\mathrm{)}}\) and detected third-harmonic signal \(\pmb{\mathrm{|}}{S}_{\pmb{\mathrm{3}}}\pmb{\mathrm{(}}z\pmb{\mathrm{)|}}\). b, Calculated PLDOS at 1,550 cm\textsuperscript{-1} for a 50-nm hBN slab on a 285-nm SiO\textsubscript{2}/Si substrate. The upper panel shows \({\rho }_{E}\) normalized to the free-space reference \({\rho }_{\pmb{\mathrm{0}}}\pmb{\mathrm{=}}{\omega }^{\pmb{\mathrm{2}}}\pmb{\mathrm{/(}}{\pi }^{\pmb{\mathrm{2}}}{c}^{\pmb{\mathrm{3}}}\pmb{\mathrm{)}}\). The normalized PLDOS \({\rho }_{E}\pmb{\mathrm{/}}{\rho }_{\pmb{\mathrm{0}}}\) (black solid curve) is compared with an illustrative power-law reference (gray dashed line). Red shading highlights enhancement above this reference. Lower panel: corresponding logarithmic height-scaling exponent \({\eta }_{\rho }\pmb{\mathrm{=-\partial ln }}{\rho }_{E}\pmb{\mathrm{/\partial ln }}z\) (red solid curve) relative to the constant reference \({\pmb{\mathrm{\eta }}}_{{\pmb{\mathrm{\rho }}}_{\pmb{\mathrm{0}}}}\) (gray dashed line). c, Relative resonant PLDOS enhancement inferred via inverse analysis from the experimental data (blue symbols) compared with the theoretical calculation (burgundy symbols) across 1,540--1,600 cm\textsuperscript{-1}, plotted above the experimental fourth-harmonic near-field decay-exponent map \(\Delta {\eta }_{{S}_{\pmb{\mathrm{4}}}}\) versus frequency and tip height (grayscale floor). d--f, Frequency-height maps of the theoretical PLDOS exponent \({\eta }_{\rho }\) (d), the background-subtracted simulated third-harmonic near-field amplitude exponent \(\Delta {\eta }_{{S}_{\pmb{\mathrm{3}}}}\) (e), and the experimental \(\Delta {\eta }_{{S}_{\pmb{\mathrm{3}}}}\) (f). Identical white dashed trajectories marking the frequency of maximum theoretical \({\eta }_{\rho }\) at each height are overlaid on d--f. Colored icons indicate the AIDAA specialist subagents contributing to each panel (legend at bottom).}\label{fig:2}
\end{figure*}

\section*{\NoCaseChange{Agentically assisted probe of PLDOS above a hyperbolic planar cavity}}

Before investigating the PLDOS above hyperbolic hBN, we configured AIDAA to execute s-SNOM studies of hyperbolic polaritons using tunable lasers (Supplementary Notes 4, 5 and 8). Briefly, a tunable infrared laser illuminates the tip and the sample---a 68-nm hBN film on a 285-nm SiO\textsubscript{2} layer on silicon (Fig. 2a). The light scattered by the tip is collected by a detector and demodulated at harmonics of the tip tapping frequency. We denote the third-harmonic signal by \({S}_{3}\). The researchers specified the material (hBN), spectral window, available s-SNOM measurement modes, instrumental and safety limits, and validation criteria, and they reviewed AIDAA's rationale, calculations and protocols at each stage. AIDAA focused on the change in scattering amplitude during tip retraction, as recorded in an approach curve \cite{ref23}. Because resonant field components with different in-plane momenta \(q\) decay over different vertical length scales, approach curves encode the momentum distribution of the near-field response. In practice, the shape of an approach curve also depends on probe geometry, momentum-selective tip-sample coupling and tapping amplitude \cite{ref24,ref25,ref26}. AIDAA therefore used simulations to test whether the decay of the detected signal would retain a signature of the PLDOS (Supplementary Note 3).

Figure 2 illustrates the key steps of the AIDAA process. For a representative 50-nm hBN model at 1,550 cm\textsuperscript{-1}, strongly confined high-momentum modes dominate the resonant PLDOS close to the surface and produce a steep initial decay (Supplementary Fig. S4, red dashed curve). However, a finite-radius probe couples weakly to the largest in-plane momenta \cite{ref25}. AIDAA accounted for finite-radius effective filtering with a phenomenological momentum-weighting factor (Supplementary Note 3). The resulting tip-weighted PLDOS (Supplementary Fig. S4, red solid curve) follows the decay profile of the near-field \(|{S}_{3}|\) calculated using the lightning-rod model (LRM) \cite{ref25} (Supplementary Fig. S4, blue curve). The close agreement gives a physical basis for using the shape of an approach curve to track changes in the PLDOS.

The PLDOS and the near-field scattering amplitude fall by several orders of magnitude with increasing height (Fig. 2b, upper plot, and Supplementary Fig. S4). To discern the resonant phononic contribution against this steep background, AIDAA calculated the local logarithmic exponent \({\eta }_{\rho }=-\partial ln {\rho }_{E}/\partial ln z\), where \(z\) is the height above the surface. For a power-law signal \(S\propto {z}^{-\eta }\), the exponent remains constant at \({\eta }_{0}\) (Fig. 2b, dashed reference). By contrast, the hyperbolic modes endow the PLDOS exponent \({\eta }_{\rho }\) with a pronounced height dependence (Fig. 2b, lower plot). Applying the same analysis to the simulated and measured scattering amplitudes puts the shapes of the two approach curves on a common footing. The scattering exponents describe the coupled tip-sample response, while \({\eta }_{\rho }\) describes the PLDOS above the unperturbed sample.

Across the upper Reststrahlen band, AIDAA generated frequency-height maps of the theoretical PLDOS exponent \({\eta }_{\rho }\) and of the simulated third-harmonic exponent shift \(\Delta {\eta }_{{S}_{3}}\) relative to its background (Fig. 2d,e; Supplementary Note 6). Both maps show a dispersive maximum in the decay rate. The dashed curve traces the frequency of maximum \({\eta }_{\rho }\) at each height and is overlaid on the scattering map. Smaller in-plane momenta at lower frequencies give a slower vertical decay and shift the maximum to greater heights. The trajectory of the maximum thus tests whether the change is detectable in the scattering near-field signal.

To test the predictions in Fig. 2d,e, AIDAA designed a series of approach-curve measurements within the specified operating limits. Under researcher supervision, AIDAA tuned a MIRcat quantum cascade laser to each target wavenumber, checked the laser readback and microscope status, and recorded the pseudoheterodyne-demodulated signal during tip retraction \cite{ref27}. Automated post-scan checks verified scan completion and data output before analysis (Supplementary Notes 4 and 5). The resulting height-contrast map (Supplementary Fig. S8c) shows height- and frequency-dependent structure across 1,300--1,600 cm\textsuperscript{-1}, matching the spectral window identified by theory and simulation (Supplementary Note 6).

\section*{\NoCaseChange{Spatial extent of the hyperbolic PLDOS enhancement}}

The central physics question of this study is how far the electromagnetic fluctuations sustained by a hyperbolic crystal extend into vacuum. AIDAA-executed modeling and experiments establish the logarithmic decay exponent \(\eta \) as a reporter of the vertical reach of the PLDOS above the hyperbolic planar cavity.

The experimental \(\Delta {\eta }_{{S}_{3}}\) map (Fig. 2f) shows a dispersive decay-exponent maximum within the upper Reststrahlen band. A salient feature of the AIDAA-generated data and simulations is that the strongest \(\Delta {\eta }_{{S}_{3}}\) contrast and the largest calculated PLDOS enhancement occur at intermediate frequencies between the TO and LO phonons rather than at the LO resonance. Counterintuitively, the intermediate-frequency maximum persists even at separations of only tens of nanometers. In vacuum, a mode with in-plane wavevector \(q\gg \omega /c\) produces an evanescent field with a vertical amplitude decay length \({\kappa }^{-1}=[{q}^{2}-(\omega /c{)}^{2}{]}^{-1/2}\approx 1/q\). Therefore, short-wavelength modes with large \(q\) near the LO frequency are expected to dominate the PLDOS within tens of nanometers of the surface, at variance with the observations in Fig. 2f and the calculations in Fig. 1b. AIDAA resolved the discrepancy by systematically examining phonon dissipation. Real-space polariton imaging (Supplementary Note 8 and Supplementary Figs. S9b and S10) shows that in-plane propagation losses increase as the frequency approaches LO. As a result, the flat region of the \((\omega ,q)\) dispersion is strongly damped, and the anticipated PLDOS enhancement at the LO resonance does not materialize.

The experiments and modeling shown in Figs. 1--2 therefore establish that the ladder of \((\omega ,{q}_{i})\) dispersion branches in a finite hyperbolic slab provides an alternative route to PLDOS enhancement specific to hyperbolic media. At a given frequency between the TO and LO phonons, higher-order branches carry larger in-plane momenta. Notably, these dispersing branches offer large \(q\) away from the strongly damped LO edge (Fig. 1a; Supplementary Notes 1 and 2). The higher-order branches can therefore enhance the PLDOS well below the LO edge, without relying on the flattened dispersion. In vacuum, the field amplitude of each branch decays over a length \({\kappa }_{i}^{-1}\approx 1/{q}_{i}\) for \({q}_{i}\gg \omega /c\). Increasing the height therefore preferentially suppresses the contribution of higher-order branches, whereas lower-momentum modes closer to the TO frequency sustain the PLDOS enhancement. Consistent with vertical momentum filtering, the maximum of the experimental decay exponent \(\Delta {\eta }_{{S}_{3}}\) redshifts as the tip retracts (Fig. 2f). The measured shift follows the same trend as the calculated decay-exponent maximum (Fig. 2d) and the constant-PLDOS contours above the finite hBN film (Fig. 1b).

\begin{figure*}[tbp]
\centering
\includegraphics[width=0.89\textwidth,height=0.63\textheight,keepaspectratio]{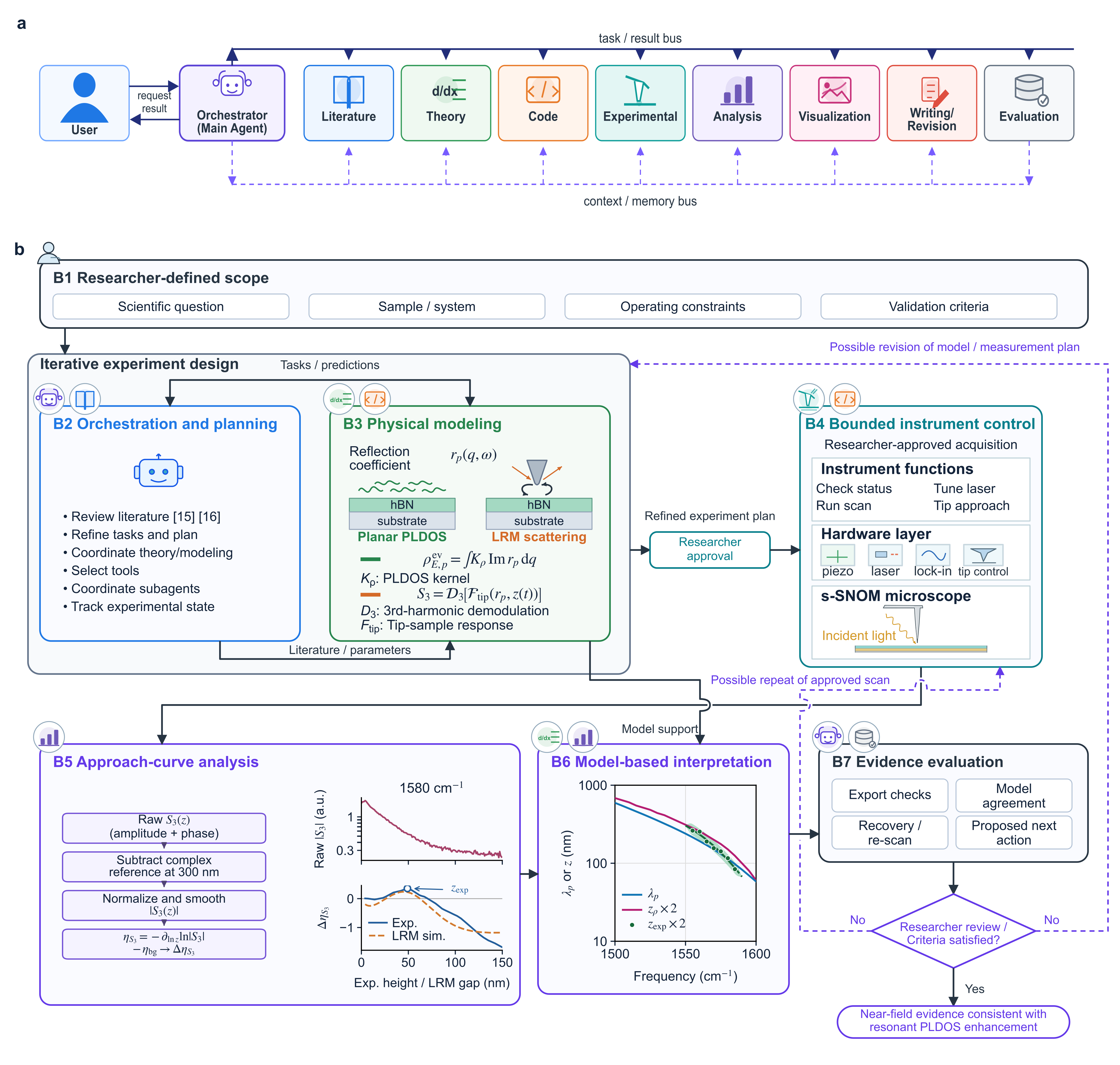}
\caption{AIDAA architecture and researcher-agent collaboration workflow. a, A central Orchestrator coordinates eight specialist subagents and communicates with the researcher. Solid arrows show task and result exchange. Dashed arrows connect the agents to shared context and memory. b, The researcher sets the objective and constraints (B1) and the Orchestrator plans the work (B2). The same sample reflection coefficient enters the planar PLDOS calculation and the lightning-rod model of finite-tip scattering (B3). The researcher authorizes instrument operation (B4), followed by approach-curve analysis (B5), model-based interpretation (B6), and evaluation with researcher review (B7). In B5, reconstruction of the complex signal and subtraction of the value at 300 nm precede normalization, smoothing and extraction of the logarithmic exponent. At 1,580 cm\textsuperscript{-1}, the upper plot shows measured \(\pmb{\mathrm{|}}{S}_{\pmb{\mathrm{3}}}\pmb{\mathrm{|}}\) versus relative tip height, and the lower plot compares measured and simulated \(\Delta {\eta }_{{S}_{\pmb{\mathrm{3}}}}\). The open marker denotes the maximum at \({z}_{\exp }\). In B6, \({\lambda }_{p}\) is the wavelength of the zeroth-order hyperbolic waveguide mode, and \(\pmb{\mathrm{2}}{z}_{\rho }\) and \(\pmb{\mathrm{2}}{z}_{\exp }\) are twice the heights of the theoretical PLDOS-exponent and experimental scattering-exponent maxima. Purple dashed paths indicate possible repeat scans or revisions to the model or plan. Colored icons identify the Orchestrator and contributing subagents.}\label{fig:3}
\end{figure*}

\section*{\NoCaseChange{AIDAA architecture and nano-optical experimentation}}

AIDAA enlists a central Orchestrator and eight specialist subagents that connect theoretical reasoning, instrument operation and data analysis (Fig. 3a). Five specialist subagents review prior evidence (Literature), develop physical models and predictions (Theory), implement numerical calculations (Code), operate instruments and monitor hardware (Experiment), and extract quantitative observables (Analysis). Two further subagents communicate the findings (Visualization and Writing), and an eighth audits the evidence and recommends refinements to agent skills and workflows (Evaluation). Each subagent maintains a separate working context without sharing the complete history. The Orchestrator combines the subagent outputs to cross-check calculations, assess data quality and examine model assumptions (Supplementary Note 4).

The Experiment subagent operates the s-SNOM through a Python interface with validated functions for laser tuning, scanning, approach-curve acquisition, status monitoring, and data export. Exposing the Python interface through the Model Context Protocol (MCP) makes the high-level functions available across agent platforms. Instrument software development kits execute the low-level commands. Instrument-specific skills encode permitted parameter ranges, preconditions and safety checks. The researchers prepare the sample and the microscope and carry out other safety-critical operations (Supplementary Note 5).

Figure 3b traces the workflow underlying the PLDOS experiments in Fig. 2. The researcher posed the question, specified the sample and measurement modes, and set the operating limits and validation criteria (B1). Drawing on the literature \cite{ref15,ref16}, the Orchestrator developed a plan and assigned tasks to specialist subagents (B2). The Theory and Code subagents used the same sample reflection coefficient, \({r}_{p}(q,\omega )\), to calculate the resonant PLDOS above the planar sample and to simulate tip scattering within the LRM (B3). Exchanges between planning and modeling refined the experimental design before the researcher authorized hardware execution (B4).

After the Experiment subagent acquired frequency-dependent approach curves, the Analysis subagent extracted the logarithmic exponent from the third-harmonic signal \({S}_{3}(z)\) (B5 and Supplementary Notes 5 and 6). Box B5 displays the measured and LRM-simulated values of \(\Delta {\eta }_{{S}_{3}}\) for a representative curve at 1,580 cm\textsuperscript{-1}. Repeating the exponent extraction at each measured frequency produced the map in Fig. 2f. Box B6 compares the calculated wavelength \({\lambda }_{p}\) of the zeroth-order hyperbolic waveguide mode with twice the heights of the theoretical and experimental exponent maxima, \({2z}_{\rho }\) and \(2{z}_{\exp }\), respectively. Across the measured range, the height of the experimental maximum tracks approximately half the calculated wavelength.

The Orchestrator assembled the evidence for researcher review against the validation criteria (B7). Automated data-integrity checks preceded the review of fit quality, model assumptions and theory-experiment agreement. The Evaluation subagent logged process failures and recommended procedural refinements (Supplementary Note 4). Researchers assessed the analysis and could request model revisions or further measurements. Supplementary Note 8 (Fig. S9c) illustrates a separate application: mapping spatial variations in both the real and imaginary parts of the polariton wavevector. Experiments with several instruments and long integration times would provide a further test of the architecture.

\begin{figure}[tbp]
\centering
\includegraphics[width=\columnwidth,height=0.24\textheight,keepaspectratio]{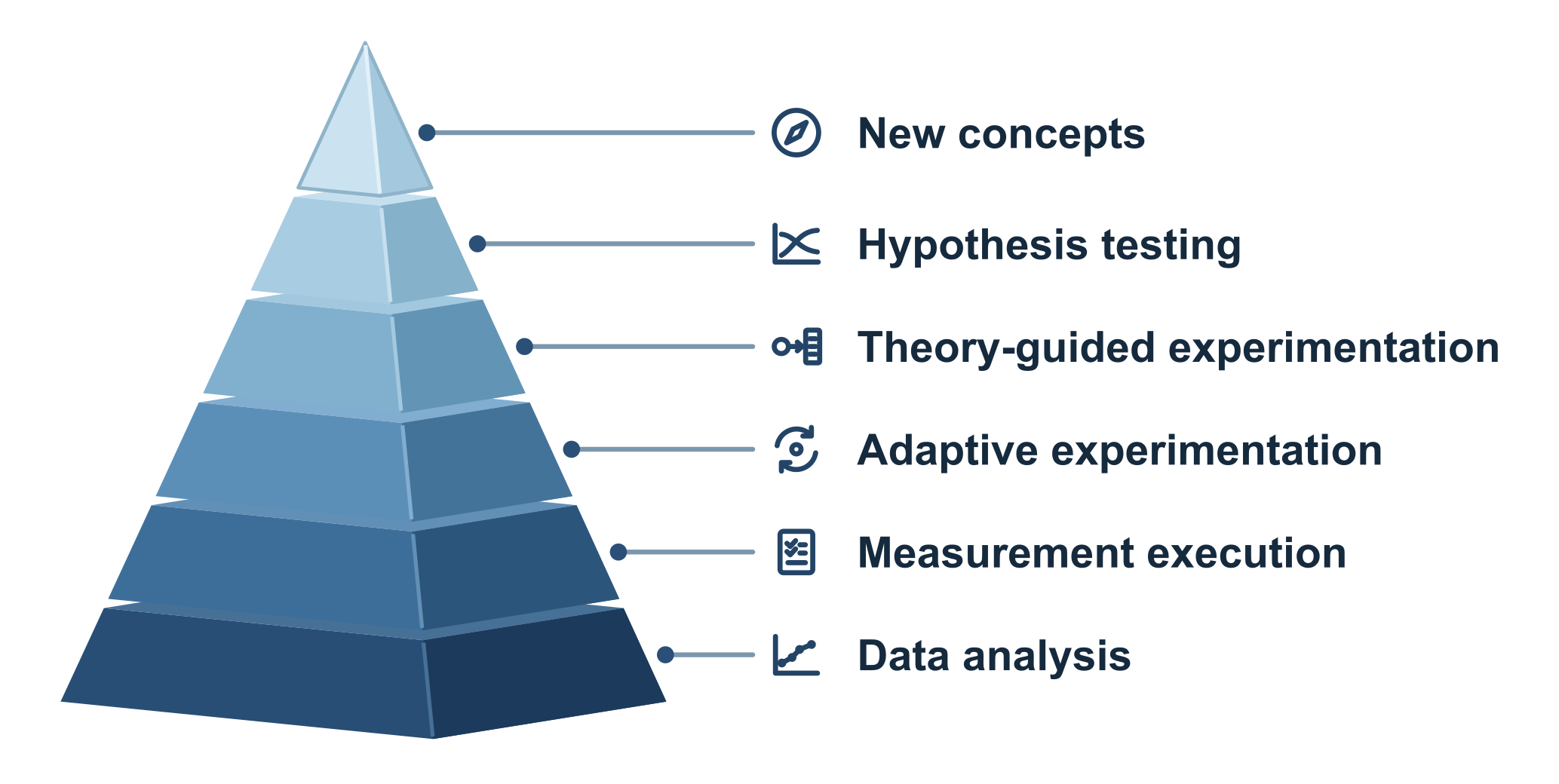}
\caption{Scientific functions for agentic experimental physics. The six tiers of the pyramid represent complementary scientific functions, ordered by decision scope from inferring relations in data to developing new concepts.}\label{fig:4}
\end{figure}

\section*{\NoCaseChange{Outlook for agentic experimental physics}}

AIDAA demonstrated that multi-agent collaboration can formulate and test a physical hypothesis in pursuit of researcher-defined objectives (Figs. 1--3). The hBN measurements and modeling offer concrete design principles for hyperbolic planar cavities. Slab thickness and distance to an active layer can be optimized to concentrate electric-field fluctuations at the layer's target transition frequency. However, the current version of AIDAA has limitations. For example, AIDAA did not use the PLDOS sum rule \cite{ref28,ref29,ref30} either to validate results or to plan measurements. Applying the relevant sum rule to broadband calculations could help determine how the enhancement within the upper Reststrahlen band redistributes spectral weight elsewhere.

More generally, agentic experimental physics requires agents capable of recognizing contradictions between measurements and the underlying physical model. Next-generation agents must be able to respond to unanticipated anomalies with targeted follow-up experiments and, if necessary, to revise the interpretation or the research direction. Future agentic systems will therefore need to formulate explicit, falsifiable hypotheses \cite{ref31}, assess experimental feasibility, and design measurements that distinguish competing physical explanations from instrumental artifacts (Fig. 4). Research-level physics benchmarks \cite{ref32} will remain an important testbed for the underlying theoretical reasoning. AIDAA provides an initial foundation for such agentic workflows.

Figure 4 displays six scientific functions for agentic experimental physics in order of decision complexity. Prior work illustrates some of these functions through symbolic regression \cite{ref33}, adaptive sampling \cite{ref34}, and automated design of quantum-optics experiments \cite{ref35}. So far, AIDAA has analyzed data, executed measurements, supported adaptive acquisition, and used theory to guide experimentation. The next step is to test competing hypotheses and use the outcome to choose subsequent measurements \cite{ref6,ref31}. For now, developing new concepts remains the responsibility of the researchers, though the human-agent division of labor is likely to evolve.

\clearpage\onecolumngrid\raggedbottom

\renewcommand{\theequation}{S\arabic{equation}}

\renewcommand{\theHequation}{supp.\arabic{equation}}

\hypertarget{supplement}{}

\pdfbookmark[0]{Supplementary Information}{book:supplement}

\begin{center}{\Large\bfseries Supplementary Information for Agentic Probe of Hyperbolic Cavities: From Theory to Experiment\par}\end{center}

\section*{\NoCaseChange{Contents}}\phantomsection\label{si:contents}

\noindent\hyperref[note:1]{Supplementary Note 1: Photonic local density of states above layered hBN \textit{(Tables S1--S2; Eqs. S1--S8)}}\par

\noindent\hyperref[note:2]{Supplementary Note 2: Electric and magnetic contributions, damping, and thin-slab geometry \textit{(Figs. S1--S3; Eqs. S9--S13)}}\par

\noindent\hyperref[note:3]{Supplementary Note 3: Relation between PLDOS and the near-field scattering response \textit{(Fig. S4; Eqs. S14--S15)}}\par

\noindent\hyperref[note:4]{Supplementary Note 4: AIDAA architecture, skills, verification, and collaboration \textit{(Fig. S5; Tables S3--S4)}}\par

\noindent\hyperref[note:5]{Supplementary Note 5: Instrument control and approach-curve acquisition \textit{(Figs. S6--S7)}}\par

\noindent\hyperref[note:6]{Supplementary Note 6: Processing and logarithmic height-scaling analysis \textit{(Fig. S8; Eq. S16)}}\par

\noindent\hyperref[note:7]{Supplementary Note 7: Tapping demodulation and inverse analysis \textit{(Eqs. S17--S18)}}\par

\noindent\hyperref[note:8]{Supplementary Note 8: Agent-driven polariton imaging and spatial propagation analysis \textit{(Figs. S9--S10; Eqs. S19--S20)}}\par

\noindent\hyperref[si:references]{Supplementary References}\par

\par\medskip\noindent\begin{minipage}{\linewidth}\small
\raggedright \textit{Index of Supplementary Figures, Tables, and Equations.} Supplementary Notes (1--8), Figures (S1--S10), Tables (S1--S4), and Equations (S1--S20) are numbered strictly in order of appearance.\par\smallskip
\centering\renewcommand{\arraystretch}{1.15}
\begin{tabular}{@{}p{0.12\linewidth}p{0.15\linewidth}p{0.65\linewidth}@{}}
\toprule
\raggedright \textbf{Figure} & \raggedright \textbf{Location} & \raggedright \textbf{Topic} \tabularnewline
\midrule
\raggedright \textbf{Fig. S1} & \raggedright Note 2 & \raggedright Full electromagnetic PLDOS decomposition (68-nm hBN stack) \tabularnewline
\raggedright \textbf{Fig. S2} & \raggedright Note 2 & \raggedright Dispersion, electric PLDOS, and decay exponent for a thin hBN slab and bulk cubic BN \tabularnewline
\raggedright \textbf{Fig. S3} & \raggedright Note 2 & \raggedright Electric PLDOS above a 68-nm hBN slab versus bulk hBN and SiC crystals \tabularnewline
\raggedright \textbf{Fig. S4} & \raggedright Note 3 & \raggedright Momentum-weighted PLDOS versus simulated LRM \(\vert {S}_{3}\vert \) decay at \(1{,}550~{\mathrm{cm}}^{-1}\) \tabularnewline
\raggedright \textbf{Fig. S5} & \raggedright Note 4 & \raggedright Researcher-gated multi-agent workflow \tabularnewline
\raggedright \textbf{Fig. S6} & \raggedright Note 5 & \raggedright Three-layer prompt-to-hardware control architecture \tabularnewline
\raggedright \textbf{Fig. S7} & \raggedright Note 5 & \raggedright Supervised approach-curve workflow, raw \(1{,}495~{\mathrm{cm}}^{-1}\) trace, and fault recovery \tabularnewline
\raggedright \textbf{Fig. S8} & \raggedright Note 6 & \raggedright Processed height-contrast maps for theory, simulation, and experiment \tabularnewline
\raggedright \textbf{Fig. S9} & \raggedright Note 8 & \raggedright Agent-acquired hBN polariton imaging, dispersion, and spatial gradients \tabularnewline
\raggedright \textbf{Fig. S10} & \raggedright Note 8 & \raggedright Experimental polariton propagation quality factor \(Q={q}^{'}/{q}^{''}\) \tabularnewline
\bottomrule
\end{tabular}\par\end{minipage}\par\medskip

\section*{\NoCaseChange{Supplementary Note 1: Photonic local density of states above layered hBN}}\phantomsection\label{note:1}

Throughout this Supplementary Information, PLDOS denotes the photonic (electromagnetic) local density of states, which we separate into electric, magnetic, propagating, and evanescent channels. We evaluate the field in vacuum at height \(z\) above a laterally uniform \(\mathrm{hBN}/{\mathrm{SiO}}_{2}/\mathrm{Si}\) multilayer whose hBN optic axis is normal to the interfaces. We model each layer of the planar stack (Main Fig. 1) as a local, linear, reciprocal, and nonmagnetic medium.

The fluctuation-dissipation theorem \cite{ref11} gives the symmetrized equilibrium spectral energy density per unit angular frequency as

\begin{equation}
\begin{gathered}
u(\omega ,z,T)={\Theta }_{\mathrm{sym}}(\omega ,T)[{\rho }_{E}(\omega ,z)+{\rho }_{H}(\omega ,z)], \\
{\Theta }_{\mathrm{sym}}(\omega ,T)=\frac{\hbar \omega }{2}\coth \,\left(\frac{\hbar \omega }{2{k}_{B}T}\right).
\end{gathered}
\label{eq:S1}
\end{equation}

The electric contribution is \({u}_{E}={\varepsilon }_{0}\langle {\pmb{\mathrm{E}}}^{2}{\rangle }_{\omega }/2={\Theta }_{\mathrm{sym}}{\rho }_{E}\), where \({\Theta }_{\mathrm{sym}}=\hbar \omega /2\) at zero temperature. The electric and magnetic Green tensors of Ref. \cite{ref11} define the channel densities

\begin{equation}
\begin{gathered}
{\rho }_{E,H}(\omega ,z)=\frac{\omega }{\pi {c}^{2}}\operatorname{Im}\,\operatorname{Tr}\,{\pmb{\mathrm{G}}}_{E,H}(\pmb{\mathrm{r}},\pmb{\mathrm{r}},\omega ), \\
\rho ={\rho }_{E}+{\rho }_{H}, \\
{\rho }_{0}=\frac{{\omega }^{2}}{{\pi }^{2}{c}^{3}}.
\end{gathered}
\label{eq:S2}
\end{equation}

In free space, the electric and magnetic contributions are equal, \({\rho }_{E,0}={\rho }_{H,0}={\rho }_{0}/2\). Main Fig. 1b and Supplementary Figs. S2 and S3 normalize the electric PLDOS to \({\rho }_{E,0}={\rho }_{0}/2\). Main Fig. 2b and Supplementary Figs. S1 and S4 instead use the total vacuum density \({\rho }_{0}\). We quote optical frequencies as wavenumbers \(\tilde{\nu }\) in \({\mathrm{cm}}^{-1}\), with \(\omega =2\pi c\tilde{\nu }\) and \({k}_{0}=2\pi \tilde{\nu }\), and give the in-plane angular wavevector \(q\) in \({rad~cm}^{-1}\).

\subsection*{Dielectric response and layered reflection coefficients}

We describe hexagonal boron nitride with the uniaxial Lorentz model of Geick, Perry, and Rupprecht \cite{ref12}. Along the in-plane (\(j=t\)) and out-of-plane (\(j=z\)) axes, the permittivity is

\begin{equation}
{\varepsilon }_{j}(\tilde{\nu })={\varepsilon }_{\infty ,j}+\sum\limits_{m} \frac{{A}_{jm}}{{\nu }_{jm}^{2}-{\tilde{\nu }}^{2}-i{\gamma }_{jm}\tilde{\nu }}.
\label{eq:S3}
\end{equation}

\par\medskip\noindent\begin{minipage}{\linewidth}\small
\raggedright \textbf{Supplementary Table S1 | Unscaled Lorentz dielectric parameters for hBN \cite{ref12}.}\par\smallskip
\centering\renewcommand{\arraystretch}{1.15}
\begin{tabular}{@{}lrrrr@{}}
\toprule
\textbf{Axis} & \({\varepsilon }_{\infty }\) & \(A\) \textbf{(}\({\mathrm{cm}}^{-2}\)\textbf{)} & \({\nu }_{m}\) \textbf{(}\({\mathrm{cm}}^{-1}\)\textbf{)} & \(\gamma \) \textbf{(}\({\mathrm{cm}}^{-1}\)\textbf{)} \tabularnewline
\midrule
In-plane (\(x,y\)) & 4.95 & \(1.23\times {10}^{5}\) & 767 & 35 \tabularnewline
In-plane (\(x,y\)) & 4.95 & \(3.49\times {10}^{6}\) & 1,367 & 29 \tabularnewline
Normal (\(z\)) & 4.10 & \(3.26\times {10}^{5}\) & 783 & 80 \tabularnewline
\bottomrule
\end{tabular}\par\end{minipage}\par\medskip

For the substrate, we use \({\varepsilon }_{\mathrm{Si}}=11.7+1.37\times {10}^{-6}i\). We describe the \(285-\mathrm{nm}\) \({\mathrm{SiO}}_{2}\) layer with the four-oscillator Lorentz-Gauss model of Ref. \cite{ref37}:

\begin{equation}
{\varepsilon }_{{\mathrm{SiO}}_{2}}(\tilde{\nu })=1.96+i\sum\limits_{m} {A}_{m}[w({\xi }_{m,-})-w({\xi }_{m,+})],
\label{eq:S4}
\end{equation}

where \(w\) is the Faddeeva function, \({\xi }_{m,\pm }=(\tilde{\nu }\pm {\nu }_{m}+i{\gamma }_{L,m}/2)/{\gamma }_{G,m}\), and \({A}_{m}={b}_{m}{10}^{5}\sqrt{\pi }/(2{\nu }_{m}{\gamma }_{G,m})\).

\par\medskip\noindent\begin{minipage}{\linewidth}\small
\raggedright \textbf{Supplementary Table S2 | Lorentz-Gauss oscillator parameters for the} \(285-\mathrm{nm}\) \({\mathrm{SiO}}_{2}\) \textbf{layer \cite{ref37}.}\par\smallskip
\centering\renewcommand{\arraystretch}{1.15}
\begin{tabular}{@{}rrrr@{}}
\toprule
\({b}_{m}\) & \({\nu }_{m}\) \textbf{(}\({\mathrm{cm}}^{-1}\)\textbf{)} & \({\gamma }_{L,m}\) \textbf{(}\({\mathrm{cm}}^{-1}\)\textbf{)} & \({\gamma }_{G,m}\) \textbf{(}\({\mathrm{cm}}^{-1}\)\textbf{)} \tabularnewline
\midrule
1.73 & 1,147 & 40 & 81 \tabularnewline
1.50 & 1,091 & 0.3 & 24 \tabularnewline
3.30 & 1,060 & 8 & 30 \tabularnewline
0.35 & 808 & 10 & 32 \tabularnewline
\bottomrule
\end{tabular}\par\end{minipage}\par\medskip

Within each layer \(j\), the normal wavevector components for \(s\) and \(p\) polarization are

\begin{equation}
\begin{gathered}
{k}_{z,j,s}=\sqrt{{\varepsilon }_{t,j}{k}_{0}^{2}-{q}^{2}}, \\
{k}_{z,j,p}=\sqrt{{\varepsilon }_{t,j}{k}_{0}^{2}-\frac{{\varepsilon }_{t,j}}{{\varepsilon }_{z,j}}{q}^{2}},
\end{gathered}
\label{eq:S5}
\end{equation}

where the square-root branch is chosen so that \(\operatorname{Im}\,{k}_{z}\geq 0\). Continuity of the tangential fields across the interface between neighboring layers \(i\) and \(j\) gives the Fresnel reflection amplitudes

\begin{equation}
\begin{gathered}
{r}_{ij,s}=\frac{{k}_{z,i,s}-{k}_{z,j,s}}{{k}_{z,i,s}+{k}_{z,j,s}}, \\
{r}_{ij,p}=\frac{{\varepsilon }_{t,j}{k}_{z,i,p}-{\varepsilon }_{t,i}{k}_{z,j,p}}{{\varepsilon }_{t,j}{k}_{z,i,p}+{\varepsilon }_{t,i}{k}_{z,j,p}}.
\end{gathered}
\label{eq:S6}
\end{equation}

Starting at the \({\mathrm{SiO}}_{2}/\mathrm{Si}\) interface, we calculate the effective reflection amplitude by adding one layer of thickness \({d}_{i+1}\) at a time. For either polarization \(\sigma \in \{s,p\}\), the recursion reads:

\begin{equation}
{R}_{i,\sigma }=\frac{{r}_{i,i+1,\sigma }+{R}_{i+1,\sigma }\exp \,(2i{k}_{z,i+1,\sigma }{d}_{i+1})}{1+{r}_{i,i+1,\sigma }{R}_{i+1,\sigma }\exp \,(2i{k}_{z,i+1,\sigma }{d}_{i+1})}.
\label{eq:S7}
\end{equation}

We denote the vacuum-side amplitudes by \({r}_{s}={R}_{0,s}\) and \({r}_{p}={R}_{0,p}\). In-plane translational invariance then reduces the Green tensor to an integral over in-plane wavevector. Changing to the dimensionless evanescent variable \(u=\sqrt{{\left(q/{k}_{0}\right)}^{2}-1}\) removes the light-line singularity and yields the \(p\)-polarized evanescent electric PLDOS:

\begin{equation}
\frac{{\rho }_{E,p,\mathrm{ev}}(\omega ,z)}{{\rho }_{0}}=\frac{1}{4}\int_{0}^{\infty } (1+2{u}^{2})\operatorname{Im}\,[{r}_{p}]\,\exp \,(-2{k}_{0}zu)\,du.
\label{eq:S8}
\end{equation}

In Eq. (S8), the exponential filter \(\exp \,(-2{k}_{0}zu)\) suppresses large-\(q\) modes as \(z\) increases.

\section*{\NoCaseChange{Supplementary Note 2: Electric and magnetic contributions, damping, and thin-slab geometry}}\phantomsection\label{note:2}

To separate the electric, magnetic, propagating, and evanescent channels above the \(68-\mathrm{nm}\) hBN stack, we define \(v=\sqrt{1-(q/{k}_{0}{)}^{2}}\) for propagating waves and \(u=\sqrt{{\left(q/{k}_{0}\right)}^{2}-1}\) for evanescent waves. In terms of the normalized channel densities \({R}_{X}={\rho }_{X}/{\rho }_{0}\), the Green-tensor expressions \cite{ref11} read

\begin{equation}
{R}_{E,\mathrm{pr}}=\frac{1}{2}+\frac{1}{4}\int_{0}^{1} \operatorname{Re}\,([{r}_{s}+(1-2{v}^{2}){r}_{p}]\exp \,(2i{k}_{0}zv))\,dv,
\label{eq:S9}
\end{equation}

\begin{equation}
{R}_{H,\mathrm{pr}}=\frac{1}{2}+\frac{1}{4}\int_{0}^{1} \operatorname{Re}\,([{r}_{p}+(1-2{v}^{2}){r}_{s}]\exp \,(2i{k}_{0}zv))\,dv,
\label{eq:S10}
\end{equation}

\begin{equation}
{R}_{E,\mathrm{ev}}=\frac{1}{4}\int_{0}^{\infty } [\operatorname{Im}\,{r}_{s}+(1+2{u}^{2})\operatorname{Im}\,{r}_{p}]\exp \,(-2{k}_{0}zu)\,du,
\label{eq:S11}
\end{equation}

\begin{equation}
{R}_{H,\mathrm{ev}}=\frac{1}{4}\int_{0}^{\infty } [\operatorname{Im}\,{r}_{p}+(1+2{u}^{2})\operatorname{Im}\,{r}_{s}]\exp \,(-2{k}_{0}zu)\,du,
\label{eq:S12}
\end{equation}

\begin{equation}
{R}_{E}={R}_{E,\mathrm{pr}}+{R}_{E,\mathrm{ev}},{R}_{H}={R}_{H,\mathrm{pr}}+{R}_{H,\mathrm{ev}},{R}_{\mathrm{total}}={R}_{E}+{R}_{H}.
\label{eq:S13}
\end{equation}

Supplementary Fig. S1 maps all nine channels over \(1{,}250\text{–}1{,}750~{\mathrm{cm}}^{-1}\) and heights from \(1~nm\) to \(10~\mu \mathrm{m}\). Close to the crystal, within the upper Reststrahlen band, the \(p\)-polarized evanescent electric term dominates the total PLDOS and exceeds the magnetic channel by orders of magnitude. At micrometer separations, \({R}_{\mathrm{total}}\) approaches unity (\(1.00\) at \(10~\mu \mathrm{m}\)). Propagating-wave interference adds a weak standing-wave modulation.

\par\medskip\noindent\begin{minipage}{\linewidth}
\phantomsection\label{fig:S1}\centering
\includegraphics[width=0.78\linewidth,height=0.54\textheight,keepaspectratio]{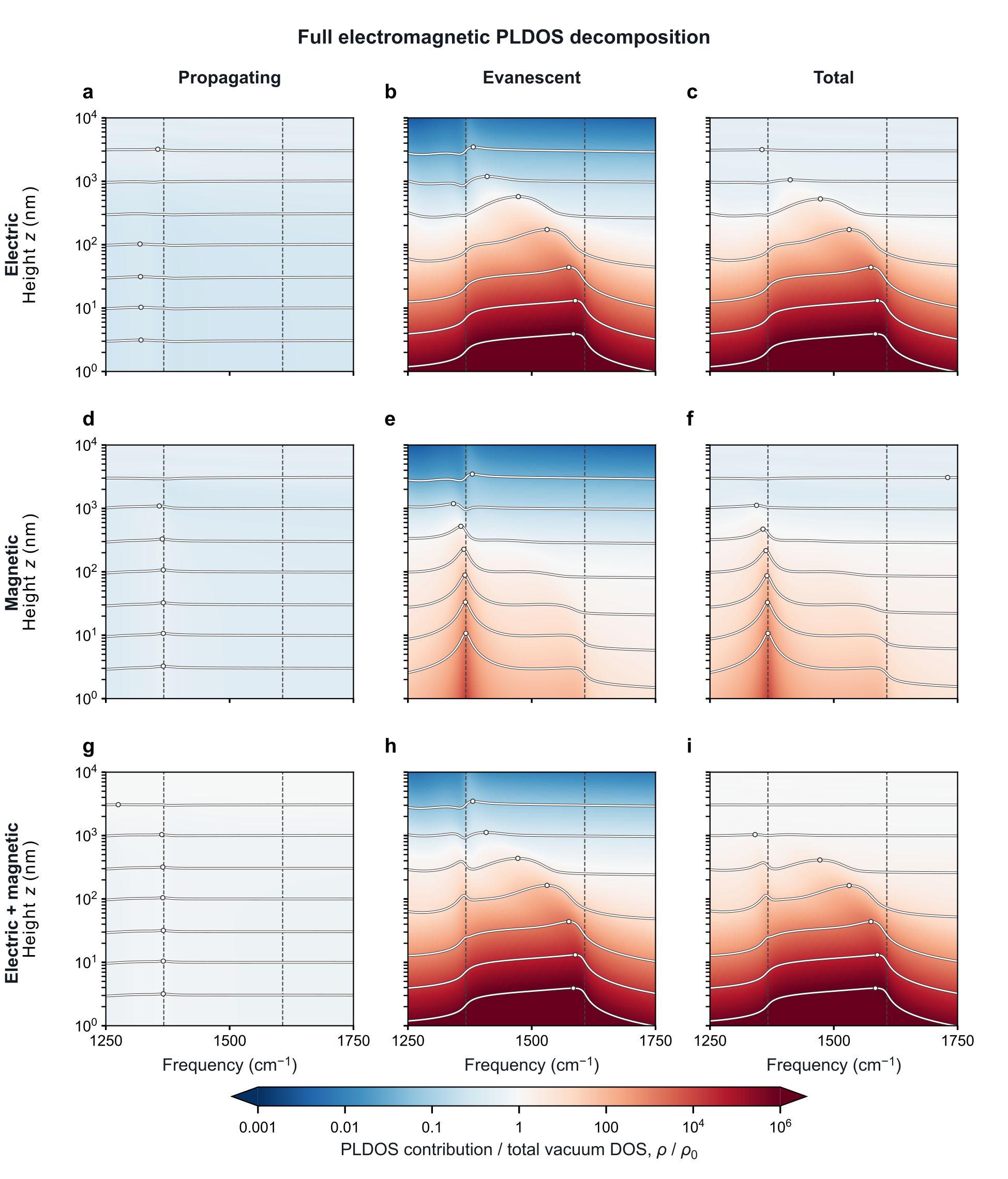}
\par\smallskip\raggedright\small \textbf{Supplementary Figure S1 | Full electromagnetic PLDOS decomposition for air / 68-nm hBN / 285-nm} \({\mathrm{SiO}}_{2}\) \textbf{/ Si.} Rows show electric (\textbf{a--c}), magnetic (\textbf{d--f}), and combined (\textbf{g--i}) contributions. Columns show the propagating, evanescent, and total channels, each normalized to the total vacuum density \({\rho }_{0}={\omega }^{2}/({\pi }^{2}{c}^{3})\). In free space, the electric and magnetic contributions are \(0.5\) each and sum to \(1\). All panels share a logarithmic color scale spanning \({10}^{-3}\text{–}{10}^{6}\). Vertical dashed lines mark the upper Reststrahlen band edges (\(1{,}367\) and \(1{,}607~{\mathrm{cm}}^{-1}\)). White traces are vertically offset spectra at the heights nearest 3, 10, 30, 100, 300, 1,000, and 3,000~nm; circles mark interior maxima.
\end{minipage}\par\medskip

\subsection*{Finite-thickness dispersion versus isotropic crystals}

For the thin hBN slab (68~nm), the electric PLDOS peak shifts to lower frequencies as the height increases, following the hyperbolic waveguide branches (Main Fig. 1; Supplementary Fig. S2, top row). For comparison, the bottom row of Supplementary Fig. S2 shows bulk cubic BN \cite{ref38}, whose permittivity is

\[
{\varepsilon }_{\mathrm{c-BN}}(\tilde{\nu })=4.19\,\frac{{1306.2}^{2}-{\tilde{\nu }}^{2}-i\,5.23\,\tilde{\nu }}{{1055.4}^{2}-{\tilde{\nu }}^{2}-i\,2.25\,\tilde{\nu }}.
\]

In bulk cubic BN, by contrast, the electric PLDOS peak stays close to the surface phonon-polariton (SPhP) resonance near \(1{,}260~{\mathrm{cm}}^{-1}\) at all heights from \(10\) to \(300~nm\).

At a fixed frequency in the upper Reststrahlen band, the total electric PLDOS above hBN can decrease monotonically with height (Supplementary Fig. S2b). The local decay exponent \(\eta =-\partial ln\,{\rho }_{E}/\partial ln\,z\) measures how steeply the PLDOS falls at each height (Supplementary Fig. S2c). Above hBN, \(\eta \) can fall, rise, and fall again while remaining positive. Because \(\eta \) stays positive, the PLDOS decreases at every height. Changes in \(\eta \) affect only how steep this decrease is: the larger \(\eta \) is, the steeper the decay. For comparison, a geometric \(1/{z}^{3}\) decay gives \(\eta =3\) at every height.

To understand why \(\eta \) varies with height above hBN, we first consider a single evanescent wave and then the sum over all such waves. For \(q>{k}_{0}\), the normal wavevector in air is imaginary, \({k}_{z}=i\kappa \) with \(\kappa =\sqrt{{q}^{2}-{k}_{0}^{2}}={k}_{0}u\). The scattering part of the Green tensor describes how the surface reflects a dipole's field back to the dipole. In Eq. (S2), this scattering part gives the surface-induced change in the electric PLDOS \cite{ref11}. Each evanescent component decays by a factor of \({e}^{-\kappa z}\) on the way to the surface and by the same factor on the way back. The contribution of each component to Eq. (S8) therefore decays exponentially with height as \({e}^{-2\kappa z}\).

For a single plane-wave component of the \(p\)-polarized evanescent field at a fixed in-plane wavevector \(q\), the local exponent \(\eta =2\kappa z\) increases linearly with height. The sum in Eq. (S8) behaves differently because the relative weights of its components change with height. The local exponent of this sum is \(2z{\langle \kappa \rangle }_{z}\). Here \({\langle \kappa \rangle }_{z}\) is the mean of \(\kappa \), with each component weighted by its contribution to the \(p\)-polarized evanescent electric PLDOS at height \(z\). The exponent of the sum therefore decreases with height wherever \({\langle \kappa \rangle }_{z}\) falls faster than \(1/z\), and increases wherever \({\langle \kappa \rangle }_{z}\) falls more slowly.

Four stages explain the nonmonotonic trend in \(\eta \) above hBN (Supplementary Fig. S2c). (1) Close to the thin slab, tightly confined, large-\(q\) modes contribute strongly to the PLDOS. The rapid decay of these modes makes the PLDOS fall steeply. (2) As the height increases, large-\(q\) modes decay faster than small-\(q\) modes. The small-\(q\) modes therefore account for a growing fraction of the PLDOS, even though their own contribution also decreases. For the evanescent contribution in Eq. (S8), \(\eta =2z{\langle \kappa \rangle }_{z}\). As the weight shifts to smaller \(q\), \({\langle \kappa \rangle }_{z}\) falls faster than \(1/z\). This \(\eta \) therefore decreases, even though the exponent of each individual mode increases. (3) Once the lowest-order waveguide mode dominates, \({\langle \kappa \rangle }_{z}\) stays close to the decay constant of that mode, which is fixed at a given frequency. For \(q\gg {k}_{0}\), this mode contributes a term proportional to \({e}^{-2qz}\), so \(\eta \approx 2qz\) increases with height. (4) At greater heights, the lowest-order mode fades. The total PLDOS then depends increasingly on evanescent waves with smaller \(q\) and on propagating waves. Both of these contributions vary more slowly with height. The exponent \(\eta \) of the total PLDOS therefore reaches a maximum and then decreases again.

In bulk cubic BN, the surface phonon branch is nearly flat at large \(q\). Changing the height therefore has little effect on the frequency at which \(\eta \) peaks (Supplementary Fig. S2a,c, bottom). In the thin hBN slab, the height at which \(\eta \) peaks decreases as the frequency approaches the upper edge of the Reststrahlen band (Supplementary Fig. S2c, top). The shift of the maximum toward the hBN surface reflects stronger mode confinement at higher frequencies.

\par\medskip\noindent\begin{minipage}{\linewidth}
\phantomsection\label{fig:S2}\centering
\includegraphics[width=0.89\linewidth,height=0.54\textheight,keepaspectratio]{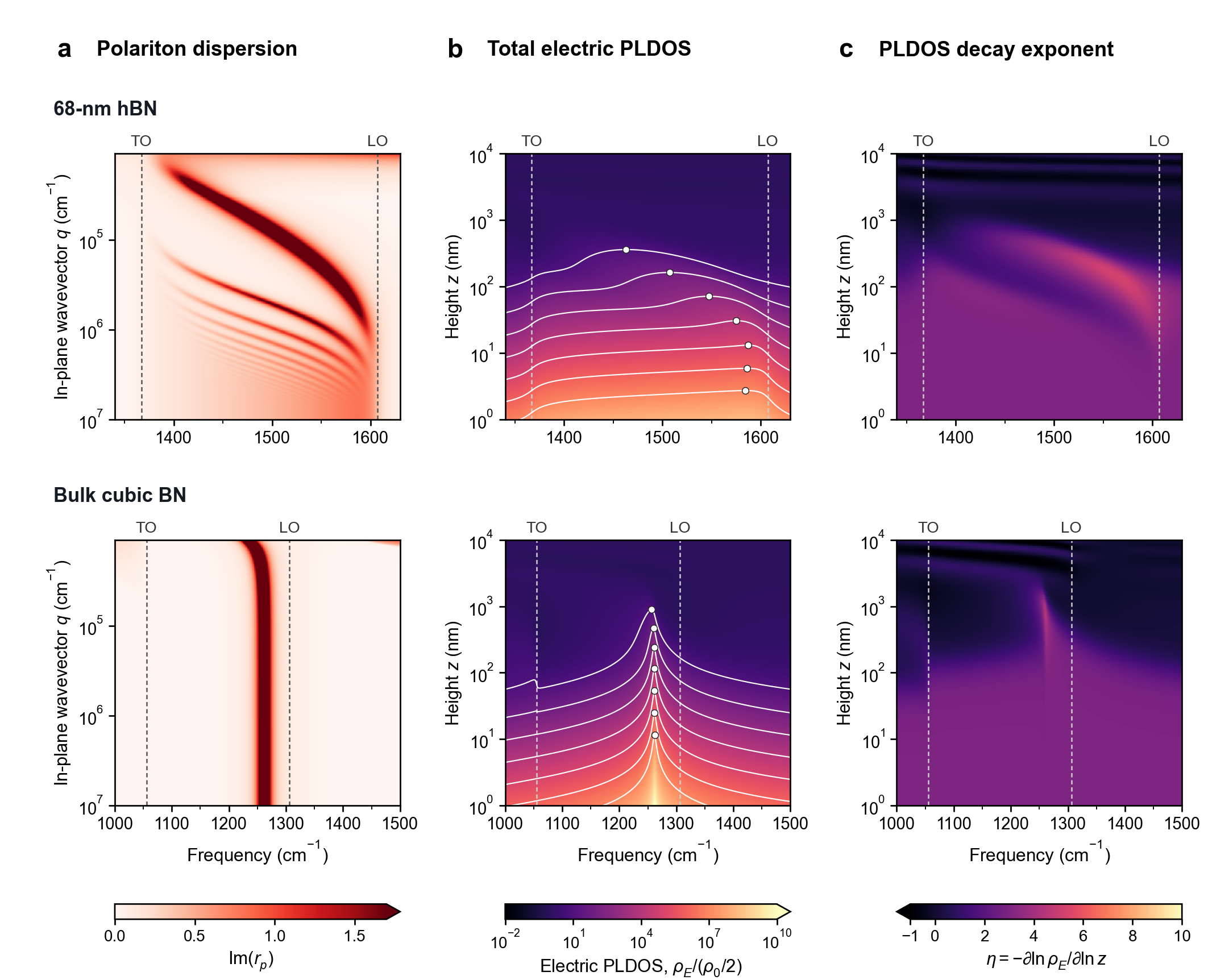}
\par\smallskip\raggedright\small \textbf{Supplementary Figure S2 | Dispersion, electric PLDOS, and local spatial decay in boron nitride.} The top row shows the \(68-\mathrm{nm}\) hBN stack (\(0.5\times \) Table S1 linewidths), and the bottom row shows bulk cubic BN \cite{ref38}. \textbf{a}, Imaginary part of the \(p\)-polarized reflection coefficient, \(\operatorname{Im}\,({r}_{p})\), versus frequency and in-plane wavevector \(q\), with \(q\) increasing downward. Dashed lines mark the TO and LO frequencies. \textbf{b}, Total electric PLDOS normalized to its vacuum value, \({\rho }_{E}/{\rho }_{E,0}\). White contours mark decades from \({10}^{1}\) to \({10}^{7}\), and circles mark the greatest height that each contour reaches. \textbf{c}, Local vertical decay exponent \(\eta =-\partial ln\,{\rho }_{E}/\partial ln\,z\) as a function of height and frequency.
\end{minipage}\par\medskip

We also compare the \(68-\mathrm{nm}\) hBN slab in Supplementary Fig. S3 with a bulk hBN crystal that has the slab's dielectric tensor and an isotropic bulk SiC crystal \cite{ref39}. The permittivity of bulk SiC is

\[
{\varepsilon }_{\mathrm{SiC}}(\tilde{\nu })=6.7\,\frac{{969}^{2}-{\tilde{\nu }}^{2}-i\,4.76\,\tilde{\nu }}{{793}^{2}-{\tilde{\nu }}^{2}-i\,4.76\,\tilde{\nu }}.
\]

As the height increases through \(10\), \(100\), and \(300~nm\), the enhancement peak of the thin hBN slab redshifts strongly, from \(1{,}588\) to \(1{,}474~{\mathrm{cm}}^{-1}\) (Fig. S3a). Over the same heights, the enhancement peaks of the bulk hBN crystal (Fig. S3a) and the bulk SiC crystal (Fig. S3b) stay essentially fixed in frequency. We therefore attribute the height-dependent redshift to the dispersion of hyperbolic modes confined within the slab.

\par\medskip\noindent\begin{minipage}{\linewidth}
\phantomsection\label{fig:S3}\centering
\includegraphics[width=0.92\linewidth,height=0.54\textheight,keepaspectratio]{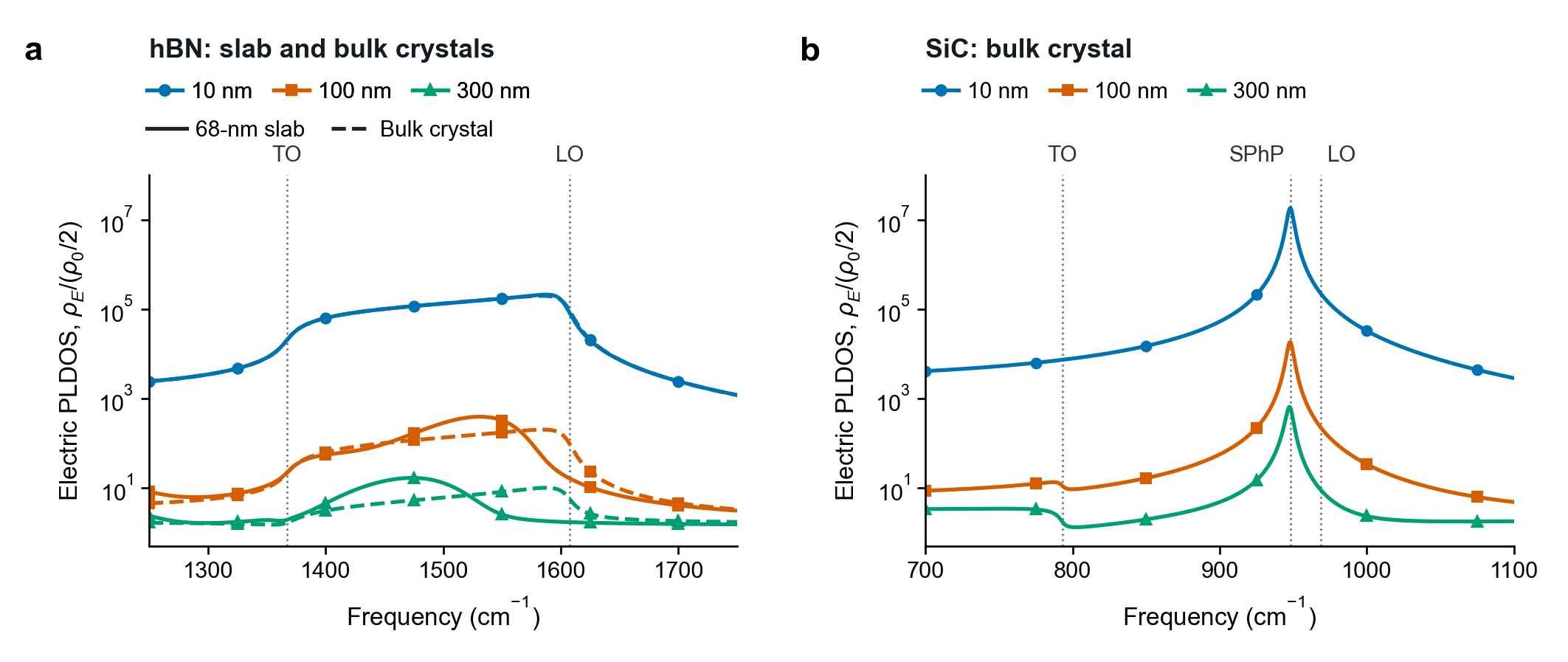}
\par\smallskip\raggedright\small \textbf{Supplementary Figure S3 | Electric PLDOS above a supported thin hBN slab versus bulk crystals.} Both panels show \({\rho }_{E}/{\rho }_{E,0}\) in air at \(z=10\), \(100\), and \(300~nm\) on a common logarithmic scale. \textbf{a}, Spectra for the \(68-\mathrm{nm}\) hBN slab (solid) and for the bulk hBN crystal with identical dielectric parameters (dashed); vertical guides mark the upper-band TO and LO frequencies. \textbf{b}, Spectra for the bulk SiC crystal \cite{ref39}; vertical guides mark \(\mathrm{TO}\) (\(793~{\mathrm{cm}}^{-1}\)), the lossless SPhP resonance (\(948~{\mathrm{cm}}^{-1}\)), and \(\mathrm{LO}\) (\(969~{\mathrm{cm}}^{-1}\)).
\end{minipage}\par\medskip

\section*{\NoCaseChange{Supplementary Note 3: Relation between PLDOS and the near-field scattering response}}\phantomsection\label{note:3}

The planar evanescent PLDOS and a demodulated s-SNOM harmonic both depend on the sample reflection coefficient \({r}_{p}(q,\omega )\), but they sample \({r}_{p}\) through different operators. At fixed \(\omega \), Eq. (S8) can be written as a linear, real integral over in-plane momentum:

\begin{equation}
\begin{aligned}{\rho }_{E,p,\mathrm{ev}}(\omega ,z) & =\int_{{k}_{0}}^{\infty } {K}_{\rho }(q,z)\,\operatorname{Im}\,[{r}_{p}(q,\omega )]\,dq, \\ {K}_{\rho }(q,z) & =\frac{{\rho }_{0}\,q(2{q}^{2}-{k}_{0}^{2})}{4{k}_{0}^{3}\sqrt{{q}^{2}-{k}_{0}^{2}}}\,{e}^{-2z\sqrt{{q}^{2}-{k}_{0}^{2}}},\end{aligned}
\label{eq:S14}
\end{equation}

where the planar momentum-height kernel \({K}_{\rho }(q,z)\) determines how strongly the modes of wavevector \(q\) contribute at height \(z\). The \(n\)-th harmonic near-field scattering amplitude instead combines finite-tip electrodynamics with tapping demodulation \cite{ref23,ref24,ref25,ref26,ref27}:

\begin{equation}
{S}_{n}(\omega ,z)={D}_{n}[{F}_{\mathrm{tip}}({r}_{p}(q,\omega ),z(t))].
\label{eq:S15}
\end{equation}

In Eq. (S15), \({F}_{\mathrm{tip}}\) is the complex finite-tip scattering operator, which couples incident and collected fields through repeated tip-sample reflections. The operator \({D}_{n}\) then extracts the \(n\)-th Fourier harmonic over the periodic tapping trajectory \(z(t)\). Because \({F}_{\mathrm{tip}}\) is complex and nonlinear, \({S}_{n}\) mixes \(\operatorname{Re}\,({r}_{p})\) and \(\operatorname{Im}\,({r}_{p})\) and filters in-plane momenta differently from \({K}_{\rho }(q,z)\). The PLDOS and near-field spectra are therefore different projections of the same electromagnetic response.

\subsection*{Finite-tip momentum filtering and vertical decay}

We model the metallic s-SNOM tip as a localized dipole whose effective distance from the surface is \({a}_{\mathrm{eff}}\) \cite{ref15,ref24,ref25,ref26}. The tip's coupling peaks for in-plane wavevectors near \(q\sim 1/{a}_{\mathrm{eff}}\) and rolls off exponentially at larger momenta. We model this finite-tip momentum filtering phenomenologically by multiplying the planar kernel \({K}_{\rho }(q,z)\) by \(\exp \,(-2q{a}_{\mathrm{eff}})\).

Supplementary Fig. S4 tests the dipole-like weighting at \(1{,}550~{\mathrm{cm}}^{-1}\) above a \(50-\mathrm{nm}\) hBN slab. Fitting the tip-weighted PLDOS decay to the third-harmonic amplitude \(\vert {S}_{3}\vert \) simulated with the lightning-rod model (LRM) over \(10\text{–}180~nm\) yields an effective coupling distance \({a}_{\mathrm{eff}}\approx 57~nm\). The tip-weighted PLDOS closely follows the simulated \(\vert {S}_{3}\vert \) decay over this height range. The agreement between the two decay profiles, together with the operator comparison in Eqs. (S14) and (S15), supports using s-SNOM approach curves to estimate the PLDOS.

\par\medskip\noindent\begin{minipage}{\linewidth}
\phantomsection\label{fig:S4}\centering
\includegraphics[width=0.92\linewidth,height=0.54\textheight,keepaspectratio]{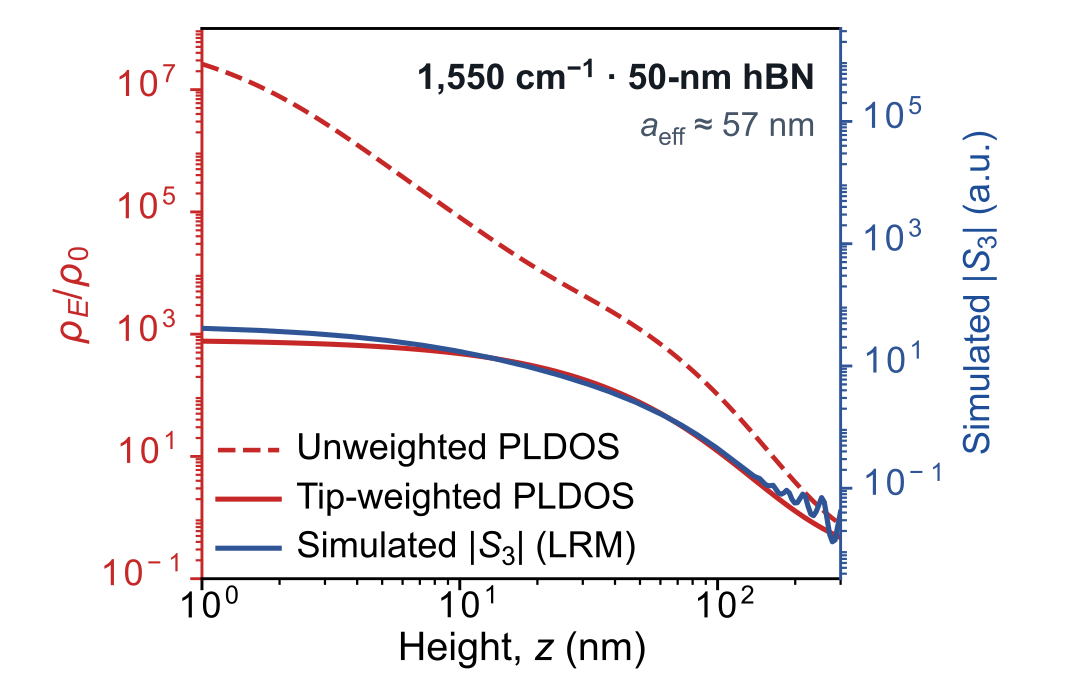}
\par\smallskip\raggedright\small \textbf{Supplementary Figure S4 | Momentum weighting and vertical decay at} \(1{,}550~{\mathrm{cm}}^{-1}\)\textbf{.} Unweighted (red dashed) and tip-weighted (red solid, \({a}_{\mathrm{eff}}\approx 57~nm\)) \(p\)-polarized evanescent electric PLDOS, normalized to \({\rho }_{0}\) (left axis), for a \(50-\mathrm{nm}\) hBN slab on \(285-\mathrm{nm}\) \({\mathrm{SiO}}_{2}/\mathrm{Si}\). The blue solid curve shows the simulated LRM third-harmonic amplitude \(\vert {S}_{3}\vert \) in native units (right axis).
\end{minipage}\par\medskip

\section*{\NoCaseChange{Supplementary Note 4: AIDAA architecture, skills, verification, and collaboration}}\phantomsection\label{note:4}

AIDAA comprises a central \textbf{Orchestrator}, eight specialist \textbf{subagents}, a library of reusable \textbf{skills}, and a persistent project workspace (Main Fig. 3a). Each subagent focuses on a single stage of the work: literature, theory, code, experiment, analysis, visualization, writing, or evaluation. The subagents share files that record the results, the parameters used, and the steps taken.

\subsection*{Reusable skills}

Rather than rewriting instrument or analysis code in every session, AIDAA stores tested procedures as reusable \textbf{skills} (Supplementary Table S3). Each skill defines what inputs it needs, what parameter ranges are allowed, how outputs are saved, and what checks must pass before a result is accepted. The reusable skills cover multilayer PLDOS integration, lightning-rod simulations, bounded s-SNOM scans and approach curve collection, data processing, fitting near-field interference fringes near crystal edges, and plotting figures.

\par\medskip\noindent\begin{minipage}{\linewidth}\small
\raggedright \textbf{Supplementary Table S3 | AIDAA specialist subagents and core domain skills.}\par\smallskip
\centering\renewcommand{\arraystretch}{1.15}
\begin{tabular}{@{}p{0.13\linewidth}p{0.38\linewidth}p{0.40\linewidth}@{}}
\toprule
\raggedright \textbf{Component} & \raggedright \textbf{Primary responsibility} & \raggedright \textbf{Core reusable skills \& artifacts} \tabularnewline
\midrule
\raggedright \textbf{Orchestrator} & \raggedright Decomposes goals, routes tasks, maintains workspace state, and prepares review packets & \raggedright Task assignments, parameter lists, and researcher review \tabularnewline
\raggedright \textbf{Literature} & \raggedright Organizes physical mechanisms, dielectric models, and experimental precedents & \raggedright Literature search, summary of prior work, comparison of physical observables \tabularnewline
\raggedright \textbf{Theory} & \raggedright Formulates testable hypotheses, analytical models, and observable definitions & \raggedright Multilayer Green-tensor PLDOS, momentum weighting, tapping kernels \tabularnewline
\raggedright \textbf{Code} & \raggedright Implements numerical solvers, convergence tests, and forward simulations & \raggedright Quadrature solvers, LRM scattering simulations, automated validation checks \tabularnewline
\raggedright \textbf{Experiment} & \raggedright Plans bounded scans, operates hardware through the SDK bridge, and monitors runs & \raggedright QCL laser tuning with readback verification, near-field imaging and approach curve collection, resumption of interrupted runs \tabularnewline
\raggedright \textbf{Analysis} & \raggedright Parses raw exports, extracts physical observables, and tests model agreement & \raggedright Near-field data processing, complex background subtraction, \(\eta \) and fringe fitting \tabularnewline
\raggedright \textbf{Visualization} & \raggedright Produces publication-quality plots and runs independent visual checks & \raggedright Data visualization \tabularnewline
\raggedright \textbf{Writing} & \raggedright Assists in drafting and revising research reports and manuscripts, and checks their consistency & \raggedright Section-rule checks, citation audits, links from text to source data and figures \tabularnewline
\raggedright \textbf{Evaluation} & \raggedright Audits workflow failures and recommends skill improvements \cite{ref40} & \raggedright Failure logging, procedural refinement, checklist updates \tabularnewline
\bottomrule
\end{tabular}\par\end{minipage}\par\medskip

\subsection*{How AIDAA verifies calculations and experimental results}

AIDAA checks calculations, measurements, and data analysis at three stages before presenting results to the researchers.

\textbullet{}  \textbf{Theoretical and numerical calculations.} Before using a solver, AIDAA checks that the solver reproduces exact physical limits to machine precision (\(\sim {10}^{-16}\)). These limits include free-space normalization (\({\rho }_{E}={\rho }_{H}={\rho }_{0}/2\)), perfect-conductor boundaries, zero-thickness and semi-infinite limits, and normal-incidence symmetry (\({r}_{s}+{r}_{p}=0\)). AIDAA also checks convergence by refining quadrature grids, momentum cutoffs, and numerical derivatives, and by cross-checking analytical and numerical implementations. For key material comparisons (Figs. S2--S3), a separate reviewer subagent independently repeats the theoretical calculations at sampled points and confirms that the results agree.

\textbullet{}  \textbf{Experimental measurements and data analysis.} During acquisition (Note 5), automated checks confirm the microscope status, laser frequency readback, scan completion, saved files, and expected signal channels. If any check fails (for example, a laser-tuning error, an unexpected microscope mode, or a communication drop), acquisition pauses immediately and previously saved files are left intact. In the frequency-dependent approach-curve sweep across \(1{,}300\text{–}1{,}625~{\mathrm{cm}}^{-1}\) (\(66\) frequencies recorded on both hBN and the adjacent \({\mathrm{SiO}}_{2}/\mathrm{Si}\) substrate), every file passed the acquisition checks without corruption. During analysis, AIDAA reads the raw experimental data and logs all processing settings and fitting constraints. Quantitative fits, such as those for the near-field interference fringes in Note 8, must reach acceptable fit quality, span enough resolved oscillation periods, and return physically reasonable parameters. AIDAA also checks how sensitive the fit results are to alternative fitting windows.

\textbullet{}  \textbf{Independent review and researcher validation.} Before comparing measurements with theory, AIDAA checks that the two observables share the same operator and normalization. For example, AIDAA compares the planar PLDOS with finite-tip LRM scattering using the same height-decay metric (Note 3). A separate reviewer subagent without write access then inspects the saved figures and data summaries and checks plotted values against the underlying data. Only results that pass both AIDAA's checks and the independent review go to the researchers, who make the final scientific decisions.

\subsection*{Researcher-gated multi-agent workflow}

Supplementary Fig. S5 generalizes the researcher-gated workflow of Main Figs. 2 and 3. The researcher defines the question, specifies which measurements the sample and instrument safely allow, and decides what counts as a valid result. The Literature, Theory, and Code subagents use published work and physical models to generate predictions and simulate s-SNOM signals. The Analysis subagent receives the model predictions and the data from the bounded scans run by the Experiment subagent. The Analysis subagent compares the measured and predicted quantities, and the Evaluation subagent reviews failed steps and suggests workflow updates \cite{ref40}. The Orchestrator gathers the results for researcher review. Solid arrows follow the main workflow, while dashed arrows show feedback loops that prompt follow-up measurements or a revised model when the validation criteria are not met.

\par\medskip\noindent\begin{minipage}{\linewidth}
\phantomsection\label{fig:S5}\centering
\includegraphics[width=0.92\linewidth,height=0.54\textheight,keepaspectratio]{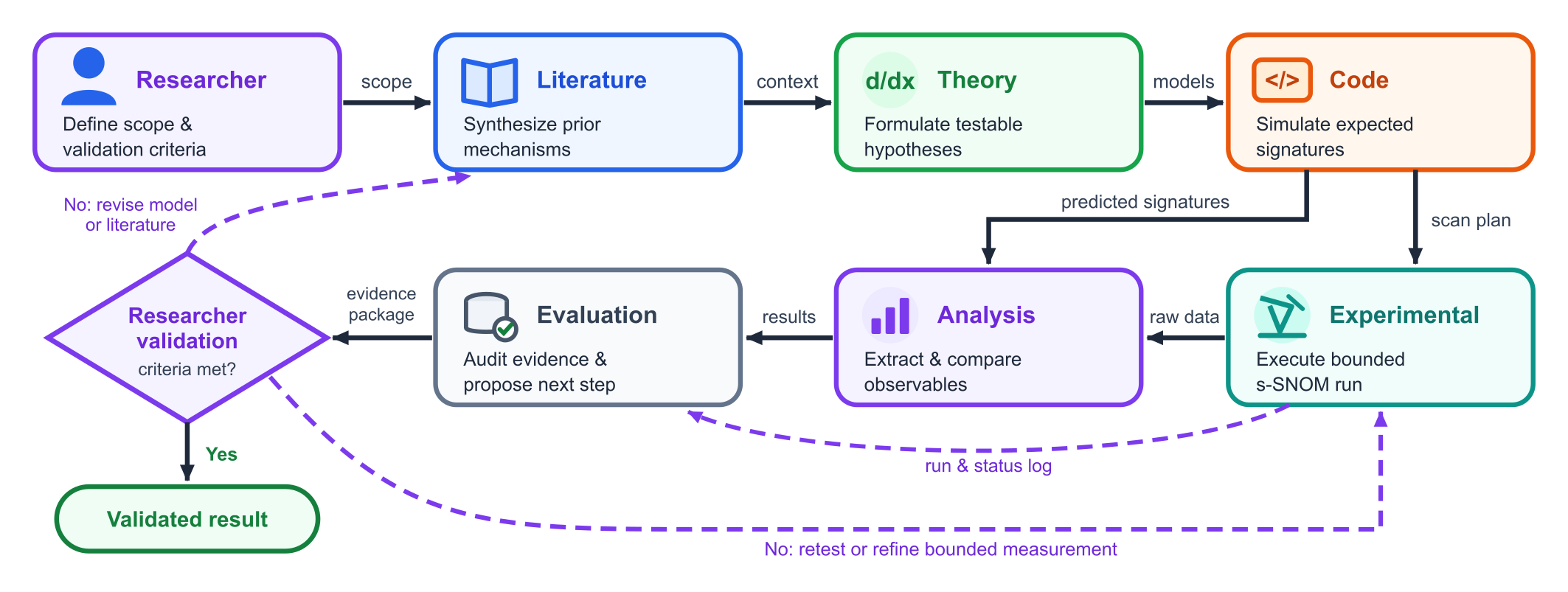}
\par\smallskip\raggedright\small \textbf{Supplementary Figure S5 | Researcher-gated multi-agent workflow.} The researcher defines the scientific scope and validation criteria (left). Six core AIDAA specialist subagents contribute: Literature synthesizes prior mechanisms, Theory develops testable hypotheses, and Code simulates expected near-field signatures. The Experiment subagent executes bounded s-SNOM runs, Analysis extracts and compares observables, and Evaluation audits the evidence. Solid arrows trace the main path to researcher validation; dashed arrows show feedback loops for follow-up measurements or a revised model when a result is not accepted \cite{ref40}.
\end{minipage}\par\medskip

\subsection*{Researcher and AIDAA contributions across the hBN study}

Most theoretical modeling, numerical calculations, and experimental control workflows in the hBN study ran on the Codex agent platform using the GPT-5.5 model with High reasoning. During modeling and diagnostics, separate Literature, Theory, and verification subagents worked in parallel, while hardware acquisition and monitoring ran through the Python SDK workflow (Supplementary Fig. S6) under researcher supervision. Supplementary Table S4 summarizes how the researchers and AIDAA divided scientific and operational responsibilities across the study.

\par\medskip\noindent\begin{minipage}{\linewidth}\small
\raggedright \textbf{Supplementary Table S4 | Researcher and AIDAA contributions across the hBN PLDOS study.}\par\smallskip
\centering\renewcommand{\arraystretch}{1.15}
\begin{tabular}{@{}p{0.14\linewidth}p{0.37\linewidth}p{0.40\linewidth}@{}}
\toprule
\raggedright \textbf{Research stage} & \raggedright \textbf{Researcher contribution} & \raggedright \textbf{AIDAA contribution} \tabularnewline
\midrule
\raggedright \textbf{Problem formulation} & \raggedright Posed the question of how far the PLDOS enhancement reaches above hBN, requested LRM modeling of approach curves, and set spectral and safety bounds for instrument control & \raggedright Translated the research questions into a multistage computational and experimental plan \tabularnewline
\raggedright \textbf{Theory \& model checks} & \raggedright Provided known references, guided parallel theory review, and evaluated observable definitions & \raggedright Formulated the planar PLDOS and LRM calculations and verified numerical convergence \tabularnewline
\raggedright \textbf{Height-scaling diagnostic} & \raggedright Posed height- and frequency-scaling questions and refined the physical interpretation & \raggedright Proposed and implemented maps of the local logarithmic exponent \(\eta (z,\tilde{\nu })\) \tabularnewline
\raggedright \textbf{Experimental data acquisition} & \raggedright Prepared the sample, cooled the detector, engaged tip contact manually, and restored instrument hardware after interruptions & \raggedright Planned the measurement parameter space, operated the instrument through the Python SDK interface, exported validated data, and resumed the interrupted experiment \tabularnewline
\raggedright \textbf{Processing \& contrast} & \raggedright Inspected the processed data and provided feedback & \raggedright Performed data processing, background subtraction, and height-contrast integration, then checked how changing the fitting window affected the results \tabularnewline
\raggedright \textbf{Physical interpretation} & \raggedright Evaluated physical conclusions, coauthor questions, and manuscript claims & \raggedright Performed analytical derivations, ran numerical models and code to compare theory with experiment, and maintained traceable links among raw data, fits, model assumptions, and literature references \tabularnewline
\bottomrule
\end{tabular}\par\end{minipage}\par\medskip

\section*{\NoCaseChange{Supplementary Note 5: Instrument control and approach-curve acquisition}}\phantomsection\label{note:5}

AIDAA turns a researcher's measurement request into bounded microscope commands while leaving hardware-critical steps to the researcher. We first describe the three-layer control architecture (Supplementary Fig. S6) and then explain how AIDAA executed the approach-curve sweeps (Supplementary Fig. S7).

\subsection*{From research prompt to hardware execution}

Supplementary Fig. S6 separates instrument operation into three layers: \textbf{Researcher}, \textbf{AIDAA Control}, and \textbf{Hardware}. Execution follows six stages:

1. \textbf{Prompt (Researcher).} The researcher specifies what to measure, where on the sample to scan, the spectral window (for example, \(1{,}300\text{–}1{,}625~{\mathrm{cm}}^{-1}\)), the measurement mode, and what checks the data must pass.

2. \textbf{Bounded plan (AIDAA Control).} Using its saved measurement procedures, AIDAA turns the prompt into a scan plan that sets the frequency step, scan area, point count, integration time, and stopping rules.

3. \textbf{Readiness gate (Researcher).} Before automated execution begins, the researcher prepares the sample, engages tip contact manually in the microscope interface, verifies pseudoheterodyne (PsHet) mode, and locks the allowed operating bounds.

4. \textbf{Control bridge (AIDAA Control} \(\to \) \textbf{Hardware).} A Python SDK control interface executes the plan step by step after confirming that the microscope controller is connected and idle. The interface selects a quantum-cascade-laser (QCL) module with a safe margin from its tuning edge and verifies the frequency readback. The Python SDK interface then triggers the piezo retraction or scan and records the demodulated near-field signals from the lock-in amplifier. The Experiment subagent also passively tracks progress by reading run logs and saved files. In the experiments reported here, AIDAA called the validated Python SDK interface directly. Exposing the interface's control functions through the Model Context Protocol (Main Fig. 3) makes the control layer portable across agent platforms.

5. \textbf{Export gate (AIDAA Control).} After each scan, AIDAA verifies that the raw files are on disk with the expected point count and the required signal channels. AIDAA then records the completed points in a run log before passing the data to analysis.

6. \textbf{Review and fault recovery (Researcher \& Hardware).} Any laser fault, communication drop, or unexpected controller state halts the batch immediately and leaves all completed files untouched. AIDAA notifies the researcher, who then restores tip contact, instrument readiness, or detector cooling. After the operator confirms, AIDAA resumes the sweep at the first incomplete frequency.

\par\medskip\noindent\begin{minipage}{\linewidth}
\phantomsection\label{fig:S6}\centering
\includegraphics[width=0.92\linewidth,height=0.54\textheight,keepaspectratio]{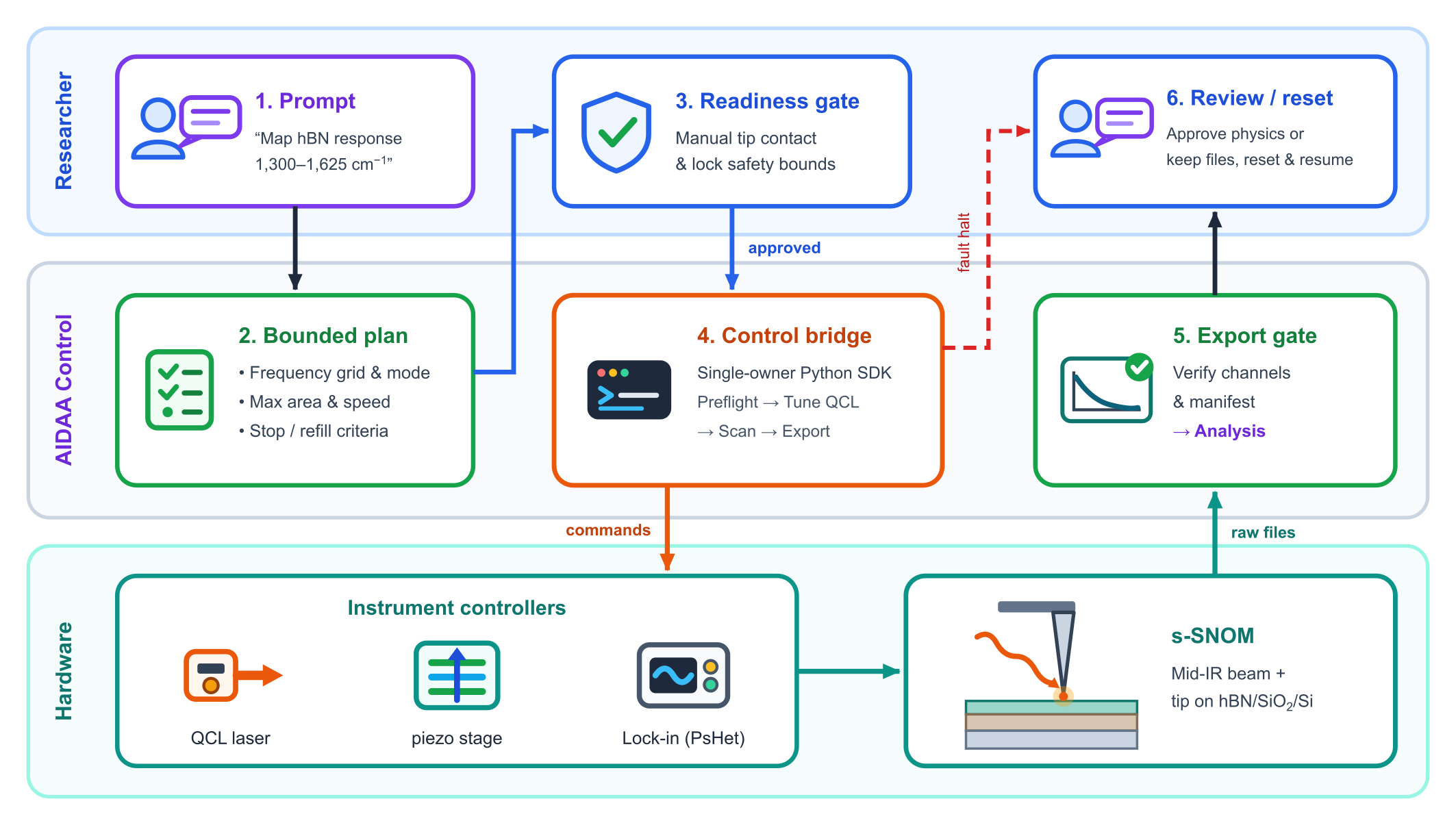}
\par\smallskip\raggedright\small \textbf{Supplementary Figure S6 | Three-layer prompt-to-hardware control architecture for s-SNOM measurements.} Three horizontal bands separate the Researcher, AIDAA Control, and Hardware layers. A natural-language prompt (1) becomes a bounded plan (2), which passes a readiness gate of manual tip engagement and safety limits (3). The plan then executes through a Python SDK bridge (4) that drives the QCL, piezo stage, and PsHet lock-in controllers. Completed scans pass an export gate (5) before scientific review (6). Hardware faults trigger an immediate halt (dashed red path); saved files are preserved, and acquisition waits until the operator restores readiness and confirms resumption.
\end{minipage}\par\medskip

\subsection*{Approach-curve acquisition and fault recovery}

Using the control workflow in Supplementary Fig. S6, AIDAA acquired height-dependent near-field approach curves across the upper Reststrahlen band of hBN (Supplementary Fig. S7a). At each wavenumber, the tip retracted vertically while the controller recorded the third- and fourth-harmonic demodulated pseudoheterodyne signals. We measured tip height \(z\) vertically from the engaged sample surface (\(z=0\); Fig. S7b).

The primary approach-curve dataset was acquired over \(1{,}300\text{–}1{,}625~{\mathrm{cm}}^{-1}\) in \(5~{\mathrm{cm}}^{-1}\) steps (\(66\) frequencies measured on both hBN and the adjacent \({\mathrm{SiO}}_{2}/\mathrm{Si}\) substrate). The paired hBN and substrate measurements underlie Main Figs. 2c (\({S}_{4}\)), 2f (\({S}_{3}\)), and 3b (B5--B6), as well as Supplementary Figs. S7c and S8c. Each curve spanned \(0.5~\mu \mathrm{m}\) in \(500\) points, with an integration time of \(102~ms\) and a median tapping amplitude of \(67.1~nm\).

\par\medskip\noindent\begin{minipage}{\linewidth}
\phantomsection\label{fig:S7}\centering
\includegraphics[width=0.92\linewidth,height=0.54\textheight,keepaspectratio]{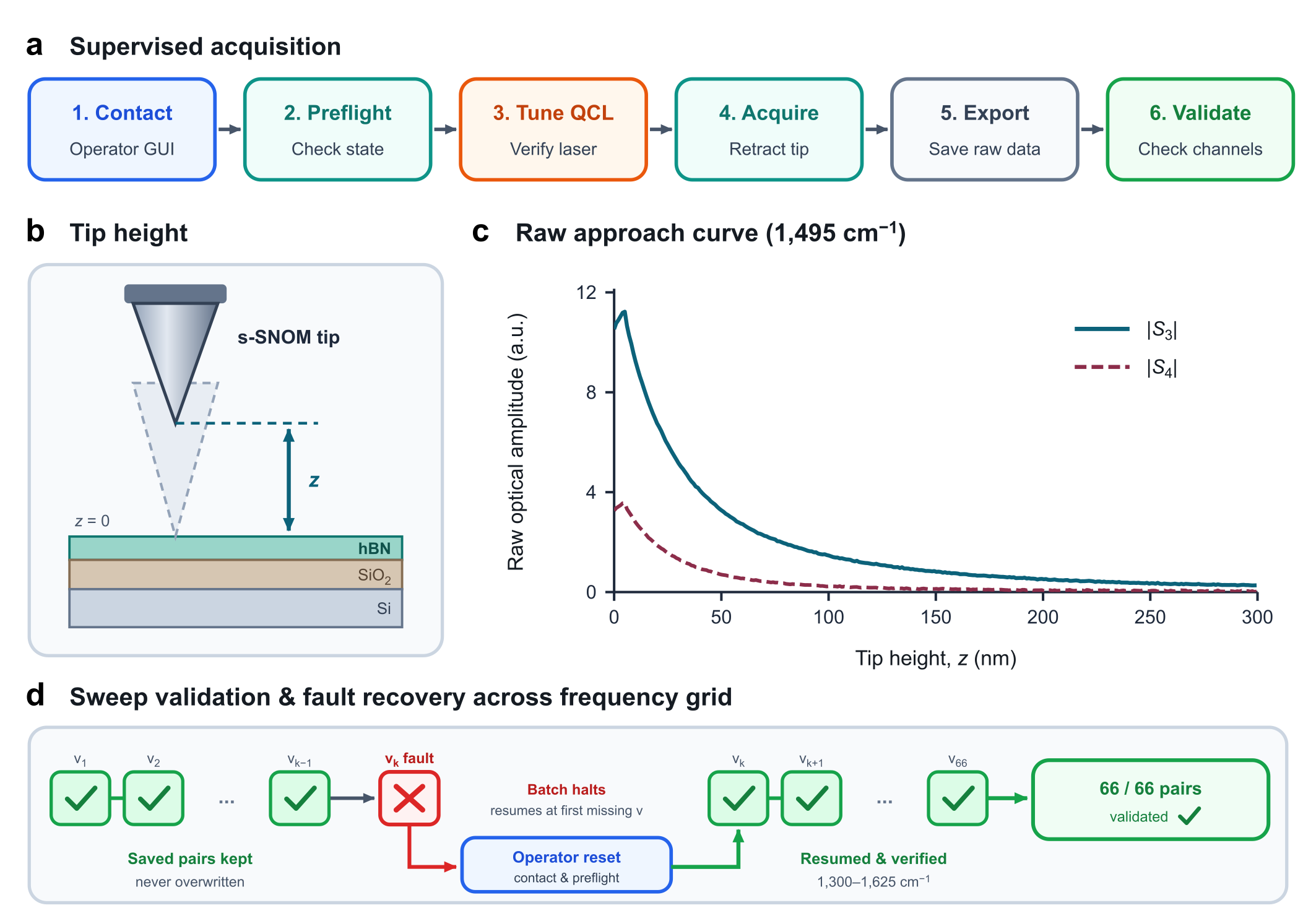}
\par\smallskip\raggedright\small \textbf{Supplementary Figure S7 | Supervised approach-curve acquisition, raw trace, and fault recovery.} \textbf{a}, Six-step execution sequence, from manual tip contact through laser tuning, tip retraction, export, and channel validation. \textbf{b}, Schematic of the retracting s-SNOM tip above \(\mathrm{hBN}/{\mathrm{SiO}}_{2}/\mathrm{Si}\), showing the tip height \(z\) measured from the sample surface (\(z=0\)). \textbf{c}, Raw, unnormalized third- and fourth-harmonic amplitudes (\(\vert {S}_{3}\vert \) and \(\vert {S}_{4}\vert \)) on hBN at \(1{,}495~{\mathrm{cm}}^{-1}\). \textbf{d}, Recovery after an interruption. If acquisition stops at \({\nu }_{k}\), the files for \({\nu }_{1}\ldots {\nu }_{k-1}\) remain intact. Once the operator restores the instrument and confirms that the sweep can continue, AIDAA resumes at \({\nu }_{k}\).
\end{minipage}\par\medskip

\section*{\NoCaseChange{Supplementary Note 6: Processing and logarithmic height-scaling analysis}}\phantomsection\label{note:6}

Before extracting local height-scaling exponents, we compare theory, LRM simulation, and experiment over a common frequency-height window (Supplementary Fig. S8). At each height, we smooth the log-amplitude spectrum across frequencies using Whittaker regularization with a second-difference penalty (\(\lambda =10\)). We let \({L}_{y}(\tilde{\nu },z)\) denote the smoothed log amplitude. At each frequency, we subtract the median log amplitude over \(180\text{–}220~nm\) from the log amplitude at each height to obtain the logarithmic height contrast:

\begin{equation}
{C}_{y}(\tilde{\nu },z)={L}_{y}(\tilde{\nu },z)-{\operatorname{median}\,}_{{z}^{'}\in [180{,}220]\,nm}{L}_{y}(\tilde{\nu },{z}^{'}).
\label{eq:S16}
\end{equation}

Across \(1{,}300\text{–}1{,}600~{\mathrm{cm}}^{-1}\), theory, simulation, and experiment show closely aligned peak positions and similar height dependence (Supplementary Fig. S8a--c).

\par\medskip\noindent\begin{minipage}{\linewidth}
\phantomsection\label{fig:S8}\centering
\includegraphics[width=0.92\linewidth,height=0.54\textheight,keepaspectratio]{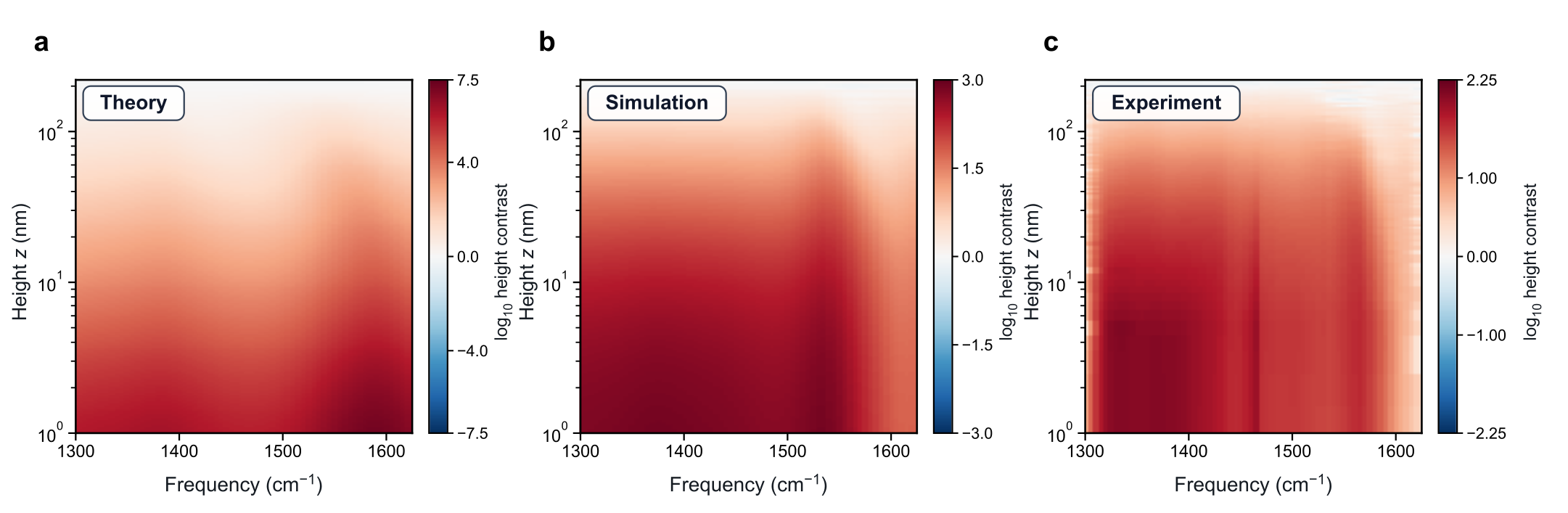}
\par\smallskip\raggedright\small \textbf{Supplementary Figure S8 | Processed height-dependent hBN responses before local-exponent extraction.} Each panel shows the frequency-dependent \({\log \,}_{10}\) height contrast referenced to the \(180\text{–}220~nm\) median, after Whittaker regularization (\(\lambda =10\)). \textbf{a}, Theoretical planar \(p\)-channel electric PLDOS. \textbf{b}, Simulated LRM third-harmonic amplitude \(\vert {S}_{3}\vert \). \textbf{c}, Experimental third-harmonic response \({O}_{3}\).
\end{minipage}\par\medskip

\subsection*{Local logarithmic decay exponent}

To separate resonance-induced changes in height dependence from the steep geometric falloff of near-field signals, AIDAA evaluates the dimensionless local logarithmic height exponent \({\eta }_{y}(z,\tilde{\nu })=-\partial ln\,y/\partial ln\,z\). AIDAA also evaluates the background-subtracted shift \(\Delta {\eta }_{y}(z,\tilde{\nu })={\eta }_{y}(z,\tilde{\nu })-{\eta }_{\mathrm{bg},y}(z)\). Multiplying the signal by the same factor at every height leaves \({\eta }_{y}\) unchanged.

Each approach curve is reconstructed as the scattered signal amplitude versus tip height and referenced to the background signal at \(300~nm\) before evaluating \({\eta }_{y}\) and \(\Delta {\eta }_{y}\). Tracking the maximum of \({\eta }_{y}\) or \(\Delta {\eta }_{y}\) across frequency and height then maps how the hyperbolic-mode response shifts with distance.

\section*{\NoCaseChange{Supplementary Note 7: Tapping demodulation and inverse analysis}}\phantomsection\label{note:7}

To infer the relative resonant PLDOS enhancement from fourth-harmonic (\({S}_{4}\)) approach curves, we account for the harmonic oscillation of the tip. For a tip with minimum height \(h\) and full excursion \(E\), the trajectory is \(z(\theta )=h+\frac{E}{2}(1-\cos \,\theta )\). Demodulating an evanescent kernel, \(\exp \,(-2\kappa z)\), with \(\kappa =\sqrt{{q}^{2}-{k}_{0}^{2}}\), then gives the \(n\)-th harmonic in closed form through the modified Bessel function \({I}_{n}\):

\begin{equation}
{D}_{n}[\rho ](h,\omega )=\int K(q,\omega )\,{e}^{-2\kappa h}\,{e}^{-\kappa E}\,{I}_{n}(\kappa E)\,dq.
\label{eq:S17}
\end{equation}

The function \(K(q,\omega )\) in Eq. (S17) is the height-independent weight in Eq. (S14) and \({Y}_{n}=\vert {D}_{n}[\rho ]\vert \). For either the measured \({S}_{4}\) curves or the modeled PLDOS channels \(Y\), subtracting the off-resonance spectral median over \(1{,}590\text{–}1{,}600~{\mathrm{cm}}^{-1}\) yields \(\Delta {\eta }_{Y}(h)={\eta }_{Y}(h)-{\eta }_{\mathrm{ref},Y}(h)\). The heights \({h}_{-}\) and \({h}_{+}\) are the two points where \(\Delta {\eta }_{Y}(h)\) crosses zero on either side of its positive peak. When we plot \(\Delta {\eta }_{Y}\) against \(\ln \,h\), the area under the curve between the two zero crossings gives the logarithm of the enhancement factor, \(\ln \,{R}_{Y}=\int_{{h}_{-}}^{{h}_{+}} \Delta {\eta }_{Y}(h)\,d\ln \,h\).

To compare the tapping-demodulated signal with the PLDOS, we rescale the experimental contrast \({R}_{\exp }\) by the theoretical ratio \({K}_{4}={R}_{\mathrm{static}}/{R}_{\mathrm{demodulated}}\) from Eq. (S17):

\begin{equation}
\begin{gathered}
{R}_{\mathrm{est}}={K}_{4}{R}_{\exp }, \\
\frac{{R}_{\mathrm{est}}}{{R}_{\mathrm{static}}}=\frac{{R}_{\exp }}{{R}_{\mathrm{demodulated}}}.
\end{gathered}
\label{eq:S18}
\end{equation}

\section*{\NoCaseChange{Supplementary Note 8: Agent-driven polariton imaging and spatial propagation analysis}}\phantomsection\label{note:8}

To measure polariton dispersion and dissipation directly across the upper Reststrahlen band, AIDAA planned, acquired, and analyzed a separate real-space hyperspectral s-SNOM dataset under researcher supervision (Supplementary Figs. S9 and S10). This near-field imaging measurement also tested the stability of the control workflow over extended operation.

\subsection*{Agent-executed hyperspectral imaging}

Using the control workflow of Note 5 (Supplementary Fig. S6), AIDAA acquired \(51\) near-field maps across \(1{,}350\text{–}1{,}600~{\mathrm{cm}}^{-1}\) in nominal \(5~{\mathrm{cm}}^{-1}\) steps. Each map covered a fixed \(7~\mu \mathrm{m}\times 3~\mu \mathrm{m}\) field of view oriented perpendicular to a straight hBN edge. Supplementary Fig. S9a shows \(24\) representative fourth-harmonic near-field amplitude (\({O}_{4}\)) images across \(1{,}394.5\text{–}1{,}545.5~{\mathrm{cm}}^{-1}\); the polariton fringe spacing decreases steadily as the frequency approaches \({\omega }_{\mathrm{LO}}\).

\par\medskip\noindent\begin{minipage}{\linewidth}
\phantomsection\label{fig:S9}\centering
\includegraphics[width=0.92\linewidth,height=0.54\textheight,keepaspectratio]{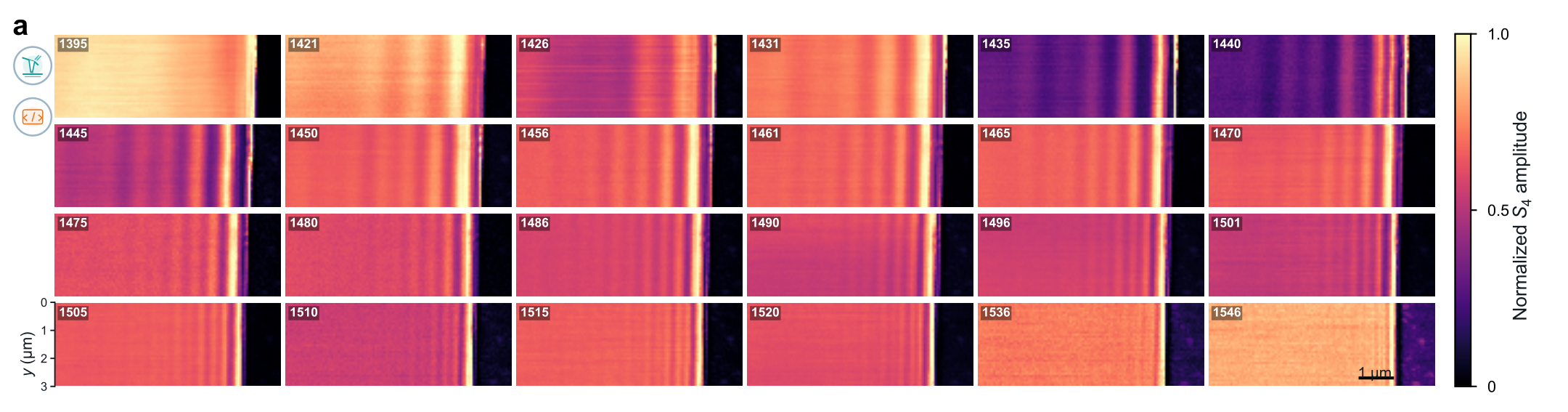}
\par\smallskip\raggedright\small \textbf{Supplementary Figure S9 | Agent-driven hyperspectral hBN polariton imaging and spatial propagation analysis.} \textbf{a}, Twenty-four representative normalized fourth-harmonic amplitude (\({S}_{4}\), channel \({O}_{4}\)) images from \(1{,}394.5\) to \(1{,}545.5~{\mathrm{cm}}^{-1}\), each covering \(7~\mu \mathrm{m}\times 3~\mu \mathrm{m}\) (\(1~\mu \mathrm{m}\) scale bar in the last frame).
\end{minipage}\par\medskip

\subsection*{Wavelength, propagation length, and quality factor}

To determine the polariton wavelength and propagation length, AIDAA aligned and averaged \(28\) edge-normal \({O}_{4}\) line profiles at each of \(27\) frequencies from \(1{,}394.5\) to \(1{,}525.0~{\mathrm{cm}}^{-1}\), with \(x=0\) at the crystal edge. Each averaged profile was fit to a damped sinusoid with a quadratic background and a cylindrical spreading factor:

\begin{equation}
y(x)={c}_{0}+{c}_{1}x+{c}_{2}{x}^{2}+\frac{A}{\sqrt{1+x/{x}_{0}}}\,{e}^{-x/L}\cos \,\left(\frac{2\pi x}{d}+\phi \right),
\label{eq:S19}
\end{equation}

with a spreading scale \({x}_{0}=0.30~\mu \mathrm{m}\). The tip launches a polariton that reflects from the crystal edge and returns to the tip. In this round-trip detection scheme, the polariton wavelength is \({\lambda }_{p}=2d\). The complex wavevector components are \({q}^{'}=\pi /d\) and \({q}^{''}=1/(2L)\), so the propagation length is \(1/{q}^{''}=2L\). The dimensionless propagation quality factor is then

\begin{equation}
Q=\frac{{q}^{'}}{{q}^{''}}=\frac{2\pi L}{d}.
\label{eq:S20}
\end{equation}

As the frequency increases across the upper Reststrahlen band toward \({\omega }_{\mathrm{LO}}\), the extracted polariton wavelength \({\lambda }_{p}\) generally decreases. By contrast, both the propagation length \(1/{q}^{''}\) and the propagation quality factor \(Q\) peak at intermediate frequency and then drop sharply as phonon losses grow near the LO edge (Supplementary Figs. S9b and S10). This rapid rise in polariton damping toward \({\omega }_{\mathrm{LO}}\) explains why the PLDOS enhancement is suppressed at the LO edge, as discussed in the main text.

To resolve lateral variations along the crystal edge, AIDAA also fit individual edge-normal profiles to extract the local wavevector components \({q}^{'}\) and \({q}^{''}\) and the lateral gradients of both components (Supplementary Fig. S9c). Across the band, the mean extracted momenta \({q}^{'}\) closely follow the primary hyperbolic waveguide branch in the calculated \(\operatorname{Im}\,({r}_{p})\) dispersion of the \(\mathrm{hBN}/{\mathrm{SiO}}_{2}/\mathrm{Si}\) stack (Supplementary Fig. S9d) \cite{ref15,ref16}.

\par\medskip\noindent\begin{minipage}{\linewidth}
\centering
\includegraphics[width=0.92\linewidth,height=0.54\textheight,keepaspectratio]{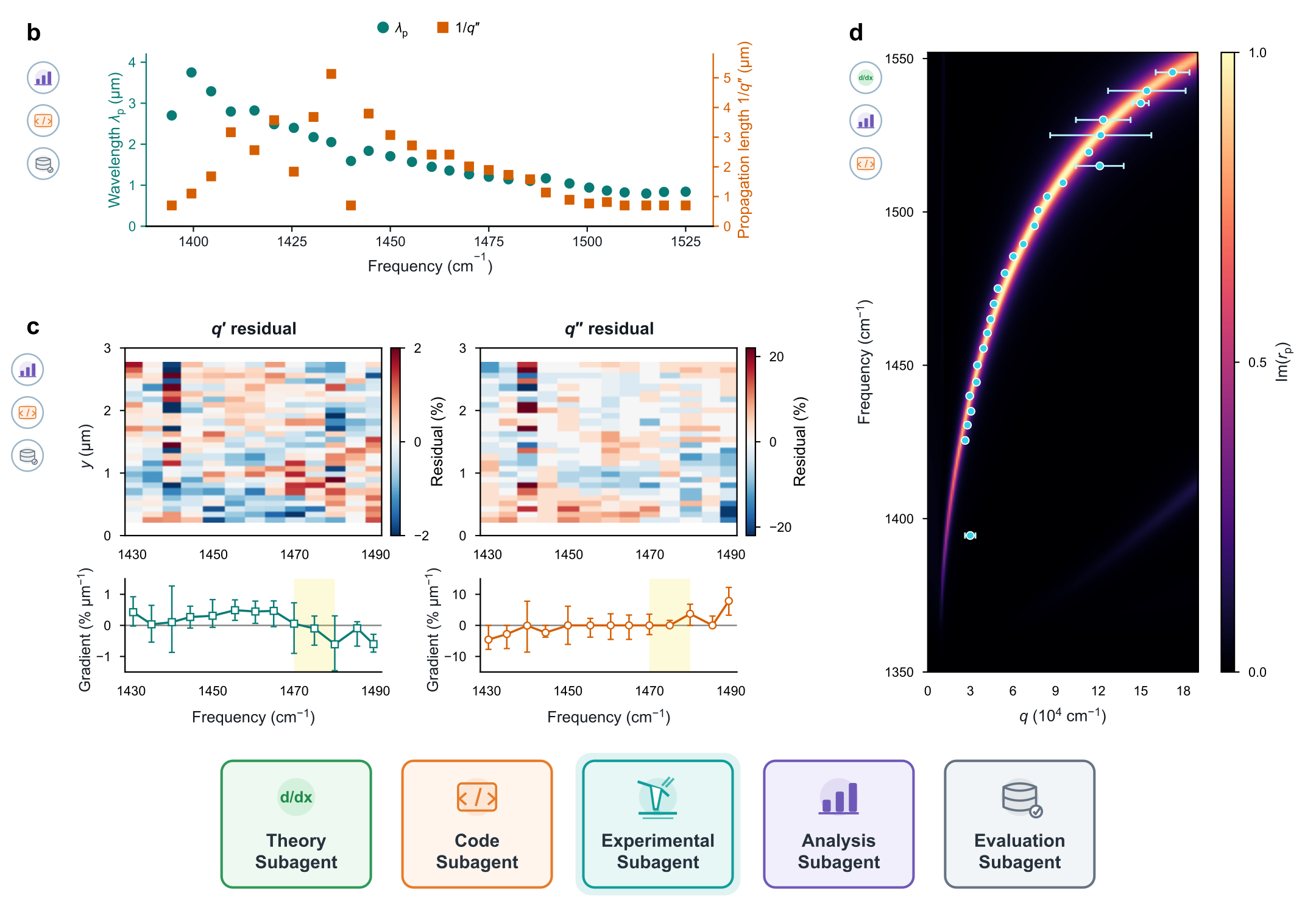}
\par\smallskip\raggedright\small \textbf{Supplementary Figure S9 (continued) |} \textbf{b}, Polariton wavelength \({\lambda }_{p}=2d\) and propagation length \(1/{q}^{''}=2L\), extracted from edge-aligned averaged \({O}_{4}\) profiles (\(x\geq 0\), Eq. S19) at \(27\) frequencies (\(1{,}394.5\text{–}1{,}525.0~{\mathrm{cm}}^{-1}\)). \textbf{c}, Fractional residuals of individual-profile fits for \({q}^{'}\) and \({q}^{''}\) versus position and frequency across \(1{,}430\text{–}1{,}490~{\mathrm{cm}}^{-1}\) (upper panels). The lower panels show the gradients of the fit residuals along the edge. The gradients reverse sign near \(1{,}470\text{–}1{,}480~{\mathrm{cm}}^{-1}\) (yellow band); vertical error bars give the gradient uncertainty across profiles. \textbf{d}, Mean polariton wavevectors \({q}^{'}\) (\(\pm 1\) sample standard deviation across accepted edge-normal profiles, \(1{,}394.5\text{–}1{,}545.5~{\mathrm{cm}}^{-1}\)) overlaid on the calculated \(\operatorname{Im}\,({r}_{p})\) for \(\mathrm{hBN}/{\mathrm{SiO}}_{2}/\mathrm{Si}\) \cite{ref15,ref16}. Colored icons denote contributing AIDAA subagents.
\end{minipage}\par\medskip

\par\medskip\noindent\begin{minipage}{\linewidth}
\phantomsection\label{fig:S10}\centering
\includegraphics[width=0.60\linewidth,height=0.54\textheight,keepaspectratio]{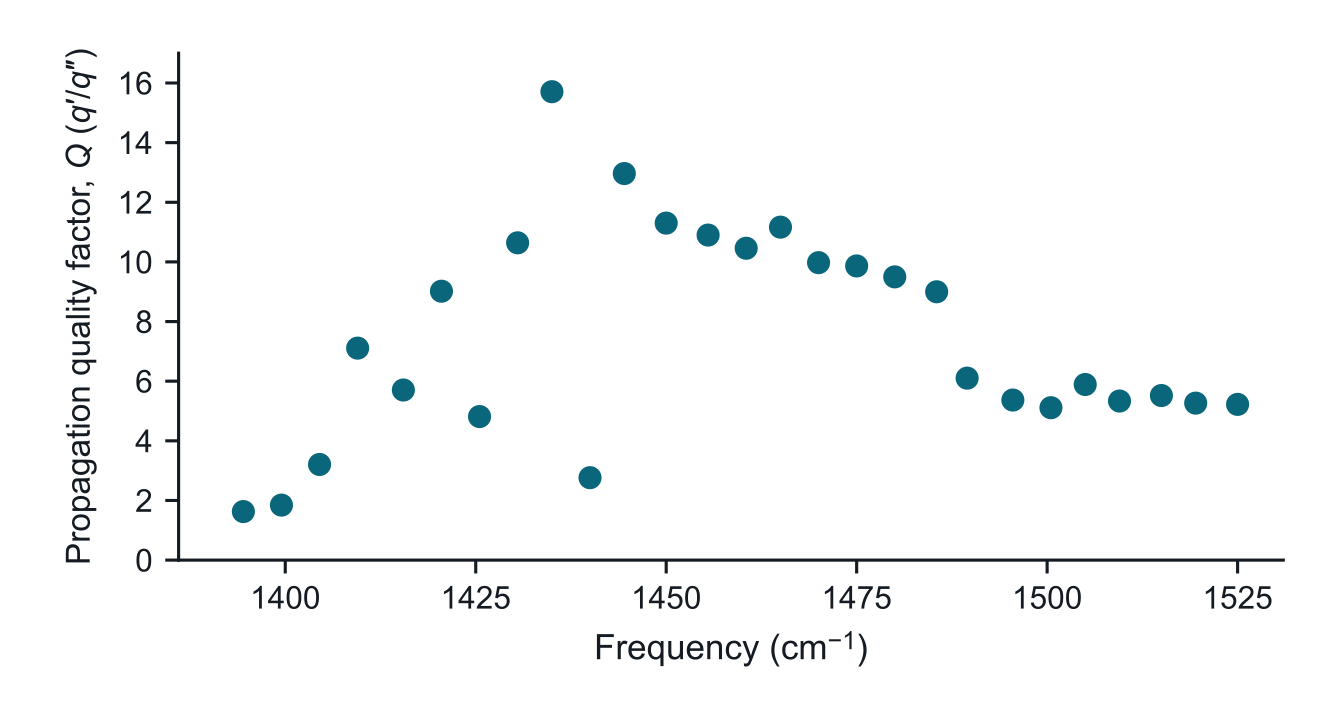}
\par\smallskip\raggedright\small \textbf{Supplementary Figure S10 | Experimental hBN polariton propagation quality factor.} Dimensionless propagation quality factor \(Q={q}^{'}/{q}^{''}=2\pi L/d\), extracted from fits to the edge-aligned averaged \({O}_{4}\) profiles at \(27\) frequencies (\(1{,}394.5\text{–}1{,}525.0~{\mathrm{cm}}^{-1}\); Eqs. S19--S20). \(Q\) peaks at \(15.7\) near \(1{,}435~{\mathrm{cm}}^{-1}\) and declines toward \(5\text{–}6\) across \(1{,}489.5\text{–}1{,}525.0~{\mathrm{cm}}^{-1}\) as polariton losses increase toward the LO edge of the upper Reststrahlen band.
\end{minipage}\par\medskip

\section*{\NoCaseChange{Supplementary References}}\phantomsection\label{si:references}

\textit{Reference numbers match those in the main manuscript.}

\begingroup\small

\noindent\hangindent=2em \hyperlink{cite.ref11}{[11]} Joulain, K. et al. Definition and measurement of the local density of electromagnetic states close to an interface. \textit{Physical Review B} \textbf{68}, 245405 (2003). \url{https://doi.org/10.1103/PhysRevB.68.245405}

\noindent\hangindent=2em \hyperlink{cite.ref12}{[12]} Geick, R., Perry, C. H. \& Rupprecht, G. Normal modes in hexagonal boron nitride. \textit{Physical Review} \textbf{146}, 543--547 (1966). \url{https://doi.org/10.1103/PhysRev.146.543}

\noindent\hangindent=2em \hyperlink{cite.ref15}{[15]} Dai, S. et al. Tunable phonon polaritons in atomically thin van der Waals crystals of boron nitride. \textit{Science} \textbf{343}, 1125--1129 (2014). \url{https://doi.org/10.1126/science.1246833}

\noindent\hangindent=2em \hyperlink{cite.ref16}{[16]} Caldwell, J. D. et al. Sub-diffractional volume-confined polaritons in the natural hyperbolic material hexagonal boron nitride. \textit{Nature Communications} \textbf{5}, 5221 (2014). \url{https://doi.org/10.1038/ncomms6221}

\noindent\hangindent=2em \hyperlink{cite.ref23}{[23]} Wang, L. \& Xu, X. G. Scattering-type scanning near-field optical microscopy with reconstruction of vertical interaction. \textit{Nature Communications} \textbf{6}, 8973 (2015). \url{https://doi.org/10.1038/ncomms9973}

\noindent\hangindent=2em \hyperlink{cite.ref24}{[24]} Esteban, R., Vogelgesang, R. \& Kern, K. Tip-substrate interaction in optical near-field microscopy. \textit{Physical Review B} \textbf{75}, 195410 (2007). \url{https://doi.org/10.1103/PhysRevB.75.195410}

\noindent\hangindent=2em \hyperlink{cite.ref25}{[25]} McLeod, A. S. et al. Model for quantitative tip-enhanced spectroscopy and the extraction of nanoscale-resolved optical constants. \textit{Physical Review B} \textbf{90}, 085136 (2014). \url{https://doi.org/10.1103/PhysRevB.90.085136}

\noindent\hangindent=2em \hyperlink{cite.ref26}{[26]} Esslinger, M. \& Vogelgesang, R. Reciprocity theory of apertureless scanning near-field optical microscopy with point-dipole probes. \textit{ACS Nano} \textbf{6}, 8173--8182 (2012). \url{https://doi.org/10.1021/nn302864d}

\noindent\hangindent=2em \hyperlink{cite.ref27}{[27]} Ocelic, N., Huber, A. \& Hillenbrand, R. Pseudoheterodyne detection for background-free near-field spectroscopy. \textit{Applied Physics Letters} \textbf{89}, 101124 (2006). \url{https://doi.org/10.1063/1.2348781}

\noindent\hangindent=2em \hyperlink{cite.ref28}{[28]} Shim, H., Fan, L., Johnson, S. G. \& Miller, O. D. Fundamental limits to near-field optical response over any bandwidth. \textit{Physical Review X} \textbf{9}, 011043 (2019). \url{https://doi.org/10.1103/PhysRevX.9.011043}

\noindent\hangindent=2em \hyperlink{cite.ref29}{[29]} Barnett, S. M. \& Loudon, R. Sum rule for modified spontaneous emission rates. \textit{Physical Review Letters} \textbf{77}, 2444--2446 (1996). \url{https://doi.org/10.1103/PhysRevLett.77.2444}

\noindent\hangindent=2em \hyperlink{cite.ref30}{[30]} Scheel, S. Sum rule for local densities of states in absorbing dielectrics. \textit{Physical Review A} \textbf{78}, 013841 (2008). \url{https://doi.org/10.1103/PhysRevA.78.013841}

\noindent\hangindent=2em \hyperlink{cite.ref37}{[37]} Ku\v{c}\'{i}rkov\'{a}, A. \& Navr\'{a}til, K. Interpretation of infrared transmittance spectra of \({\mathrm{SiO}}_{2}\) thin films. \textit{Applied Spectroscopy} \textbf{48}, 113--120 (1994). \url{https://doi.org/10.1366/0003702944027534}

\noindent\hangindent=2em \hyperlink{cite.ref38}{[38]} He, M. et al. Phonon engineering of boron nitride via isotopic enrichment. \textit{Journal of Materials Research} \textbf{36}, 4394--4403 (2021). \url{https://doi.org/10.1557/s43578-021-00426-9}

\noindent\hangindent=2em \hyperlink{cite.ref39}{[39]} Edalatpour, S., Hatamipour, V. \& Francoeur, M. Spectral redshift of the thermal near field scattered by a probe. \textit{Physical Review B} \textbf{99}, 165401 (2019). \url{https://doi.org/10.1103/PhysRevB.99.165401}

\noindent\hangindent=2em \hyperlink{cite.ref40}{[40]} Shinn, N. et al. Reflexion: Language agents with verbal reinforcement learning. \textit{Advances in Neural Information Processing Systems} \textbf{36} (2023).

\par\endgroup

\end{document}